\documentclass[aps,prx,reprint,floatfix,superscriptaddress,amsmath,amssymb,longbibliography]{revtex4-2}
\usepackage[T1]{fontenc}
\usepackage{lmodern}
\usepackage{microtype}
\usepackage{tikz}
\usetikzlibrary{arrows.meta,calc}
\usepackage[hidelinks]{hyperref}
\hypersetup{
 pdftitle={Universal Logical Gates with Bounded Error Propagation in Stabilizer Codes},
 pdfauthor={Qingyun Qian, Xiao Huang, Xiang Hao, Yueheng Shi, Yixiong Chen, Alan Yuille},
 pdfsubject={Quantum error correction and logical gate synthesis},
 pdfkeywords={stabilizer codes, logical gates, bounded spread, disjointness}}
\usetikzlibrary{decorations.pathreplacing,shapes.geometric}
\definecolor{carbon}{HTML}{16202B}
\definecolor{slate}{HTML}{485767}
\definecolor{ghost}{HTML}{C4CCD4}
\definecolor{frost}{HTML}{EEF2F6}
\definecolor{cblue}{HTML}{345DAB}
\definecolor{sky}{HTML}{5989D4}
\definecolor{cgreen}{HTML}{18764F}
\definecolor{leaf}{HTML}{49AB7A}
\definecolor{crose}{HTML}{BE325B}
\definecolor{blush}{HTML}{E16480}
\definecolor{deepblue}{HTML}{193D77}
\newcommand{\bepface}{\fontfamily{phv}\fontsize{8.5}{9.8}\selectfont}
\newcommand{\bepsmall}{\fontfamily{phv}\fontsize{7.65}{8.8}\selectfont}
\newcommand{\beplarge}{\fontfamily{phv}\fontsize{9.2}{10.7}\selectfont}
\newcommand{\bepmath}{\fontsize{10}{11}\selectfont}
\tikzset{
 bep/.style={x=1pt,y=1pt,draw=black,text=black,line width=.58pt,
   font=\bepface,inner sep=0pt,outer sep=0pt,line cap=round,line join=round},
 pnl/.style={anchor=west,font=\beplarge},
 hint/.style={font=\bepsmall,text=slate},
 gate/.style={draw=carbon,fill=frost,rounded corners=2.8pt,line width=.62pt},
 trace/.style={line width=1.05pt,-{Stealth[length=4.5pt,width=4.1pt]}},
 pointer/.style={line width=.6pt,-{Stealth[length=3.7pt,width=3.4pt]}},
 lightdash/.style={dash pattern=on 2.0pt off 1.65pt,line width=.54pt},
 bracebar/.style={decorate,decoration={brace,amplitude=3.3pt}},
 guide/.style={draw=ghost,line width=.4pt},
 axis/.style={draw=carbon,line width=.62pt,line cap=rect},
 overpass/.style={preaction={draw=white,line width=3.25pt}},
}
\newcommand{\bepCX}[3]{%
 \draw[black,line width=.72pt] (#1,#2)--(#1,#3);
 \fill[black] (#1,#2) circle (1.7pt);
 \draw[black,fill=white,line width=.72pt] (#1,#3) circle (4.45pt);
 \draw[black,line width=.72pt] (#1-4.45,#3)--(#1+4.45,#3)
     (#1,#3-4.45)--(#1,#3+4.45);}
\newcommand{\bepSlot}[3]{%
 \begin{scope}[shift={(#1,#2)},x={(1pt,0pt)},y={(.56pt,1pt)}]
 \draw[draw=#3!82!black,fill=#3!11,line width=.52pt]
      (-16,-7)--(16,-7)--(16,7)--(-16,7)--cycle;
 \foreach \u in {-12,-6,0,6,12}
   \foreach \v in {-4,0,4}{\fill[#3!80!black] (\u,\v) circle[radius=1.11pt];}
 \end{scope}}

\newtheorem{result}{Theorem}
\newtheorem{corollary}{Corollary}
\newcommand{\supp}{\operatorname{supp}}
\newcommand{\wt}{\operatorname{wt}}
\newcommand{\Span}{\operatorname{span}}
\newcommand{\Tr}{\operatorname{Tr}}
\newcommand{\PU}{\mathrm{PU}}
\newcommand{\FF}{\mathbb F_2}
\newcommand{\dmin}{\delta_{\min}}
\newcommand{\dmax}{\delta_{\max}}
\newcommand{\ket}[1]{\lvert #1\rangle}
\newcommand{\cC}{\mathcal C}
\newcommand{\cA}{\mathcal A}
\newcommand{\cP}{\mathcal P}
\newcommand{\cS}{\mathcal S}
\newcommand{\cK}{\mathcal K}
\newcommand{\cW}{\mathcal W}
\newcommand{\cY}{\mathcal Y}
\newcommand{\cQ}{\mathcal Q}
\newcommand{\Rep}{\operatorname{Rep}}

\newcommand{\ncv}{n_{\mathrm{cv}}}
\newcommand{\nw}{n_{\mathrm{w}}}

\newcommand{\done}{{\unskip\nobreak\hfil\penalty50\hskip1em\hbox{}\nobreak\hfil\(\square\)\parfillskip=0pt\finalhyphendemerits=0\par}}
\begin{document}
\title{Universal Logical Gates with Bounded Error Propagation in Stabilizer Codes}
\author{Qingyun Qian}
\affiliation{The Hong Kong University of Science and Technology (Guangzhou),
Nansha, Guangzhou, Guangdong 511400, China}
\author{Xiao Huang}
\affiliation{Department of Chemistry, Duke University, Durham, North Carolina 27708, USA}
\author{Xiang Hao}
\affiliation{School of Physical Science and Technology, Suzhou University of
Science and Technology, Suzhou, Jiangsu 215009, China}
\affiliation{Pacific Institute of Theoretical Physics, Department of Physics
and Astronomy, University of British Columbia,
Vancouver, British Columbia V6T 1Z1, Canada}
\author{Yueheng Shi}
\email[Corresponding author: ]{shiy1022@stanford.edu}
\affiliation{Department of Applied Physics, Stanford University,
Stanford, California 94305, USA}
\author{Yixiong Chen}
\email[Corresponding author: ]{ychen646@jh.edu}
\affiliation{Department of Computer Science, Johns Hopkins University,
Baltimore, Maryland 21218, USA}
\author{Alan Yuille}
\email[Corresponding author: ]{ayuille1@jhu.edu}
\affiliation{Department of Computer Science, Johns Hopkins University,
Baltimore, Maryland 21218, USA}
\date{\today}
\begin{abstract}
The Eastin--Knill theorem rules out universal transversal gates on any
error detecting quantum code, motivating logical gates that relax
transversality while keeping error propagation bounded. Here we ask
whether unitary gates preserving one fixed stabilizer codespace can be
universal as the code distance $d$ grows when each gate spreads a
single qubit fault to at most $s$ qubits and ideal recovery acts
between gates. We construct a stabilizer code family encoding
$\Theta(\log d)$ logical qubits with three generators of spread
$s\le2$ that form a dense logical group at every size by advancing
parallel logical qubits along stages of a protected Hadamard circuit.
Under local stochastic input noise at rate $p<1/210$, the logical
error per gate vanishes as $d$ grows. A variant with five generators
of depth one also achieves growing partition distance in every layer.
Conversely, for any stabilizer code and universal gates with spread
$s$ larger than one, even acting jointly across arbitrarily many
identical blocks, both the logical qubits per block and the worst case
gate count for addressed single qubit $\pi/4$ rotations grow at least
logarithmically in the minimum fractional disjointness of the logical
Pauli operators, matching our construction. For stabilizer codes with
geometrically local checks in any spatial dimension $D$ of two or
higher, we show this disjointness is $\Omega(d^{1/(D-1)})$ regardless
of excitation mobility, forcing logarithmic scaling of both resources
in $d$ even with nonlocal gates.
\end{abstract}
\maketitle

\section{Introduction}\label{sec:intro}

Quantum error correction protects information by encoding it in many
physical qubits~\cite{Shor1995,Steane1996,Gottesman1996}, and below a
threshold error rate it allows arbitrarily long
computations~\cite{AharonovBenOr2008,KnillLaflammeZurek1998,AliferisGottesmanPreskill2006}.
Recent experiments have shown that the logical error rate can fall as
the code grows~\cite{GoogleQAI2023,GoogleQAI2025} and have executed
circuits on encoded qubits~\cite{Bluvstein2024}. A useful code must
therefore do more than store information: it must also allow the
encoded information to be processed. Clifford circuits on stabilizer
states can be simulated efficiently on a classical
computer~\cite{Gottesman1998Heisenberg}, so universal computation also
needs a non-Clifford gate. Such a gate is often supplied by
magic state distillation~\cite{BravyiKitaev2005,Litinski2019} or by
code switching and gauge
fixing~\cite{PaetznickReichardt2013,Anderson2014,Bombin2015,KubicaBeverland2015,Butt2024},
at a cost in ancillas, measurements, or additional code
blocks~\cite{Campbell2017,Beverland2021}. How much
can be achieved by unitary gates that act within one fixed code is
therefore a basic question for fault-tolerant architectures.

A logical gate is useful in a fault-tolerant
computation~\cite{Shor1996,Gottesman1998} only if it
does not turn a single physical fault into an error pattern that the
next round of error correction cannot remove. Transversal gates meet
this requirement in the strongest form, since each physical qubit
interacts only with its counterparts in other blocks, but the
Eastin--Knill theorem rules out a universal transversal gate set
whenever the code detects errors on each
part~\cite{EastinKnill2009,Zeng2011}. Related limits hold beyond this
setting. Constant depth local circuits on geometrically local
stabilizer codes in $D$ dimensions are confined to the $D$th level of
the Clifford hierarchy~\cite{BravyiKonig2013,PastawskiYoshida2015}, and
codes with a continuous group of transversal gates can correct errors
only approximately~\cite{Faist2020,WoodsAlhambra2020}.
At the same time, emerging platforms with coherent qubit transport or
long range couplers, such as reconfigurable neutral atom
arrays~\cite{Bluvstein2024}, can execute permutations and sparse
two qubit layers across arbitrary spatial separations while keeping
the spread of each single qubit fault bounded. Motivated by this regime, we relax
both transversality and geometric circuit locality while retaining a
strict bound on error propagation: every gate remains a unitary
preserving the codespace, but a fault on one physical qubit may
now reach at most a bounded number $s$ of qubits. We ask whether such
gates can be universal on every member of a code family whose distance
grows, and what this costs~\cite{Webster2022,PhysicsCommons6852}.

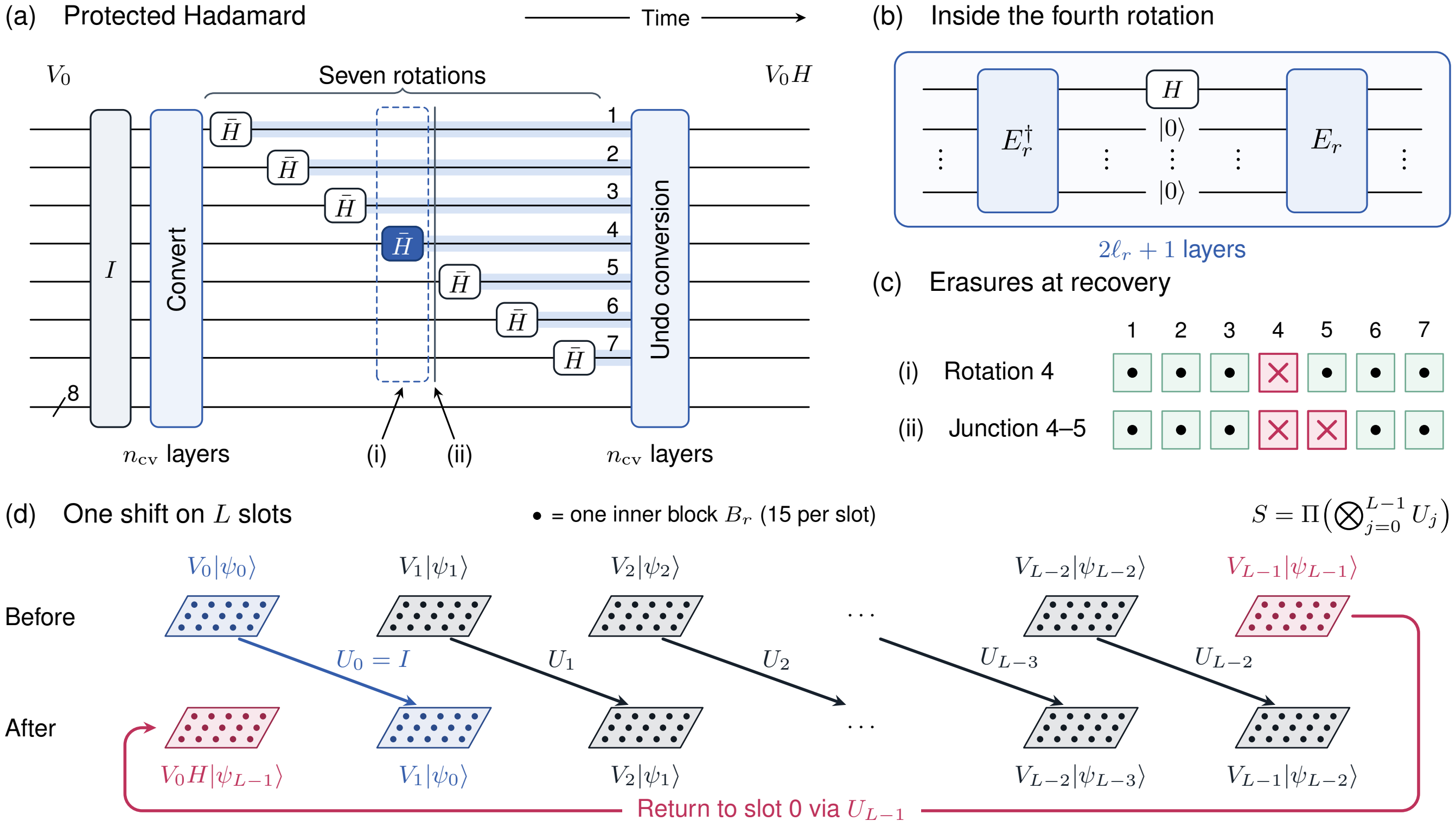
\begin{figure*}[t]
\centering
\resizebox{.995\textwidth}{!}{\begin{tikzpicture}[bep]
\path[use as bounding box] (0,0) rectangle (508,286);
\node[pnl] at (0,279) {(a)\quad Protected Hadamard};
\draw[pointer,black] (182,279)--(280,279);
\node[hint,text=black,fill=white,inner xsep=4pt] at (231,279) {Time};
\node at (19,259) {$V_0$};
\node at (274,259) {$V_0 H$};
\node at (139,259) {Seven rotations};
\draw[bracebar,slate] (70,251)--(208,251);
\foreach \r in {0,...,6}{
  \pgfmathsetmacro{\yy}{240-13.3*\r}
  \pgfmathsetmacro{\xx}{79+20*\r}
  \draw[sky!24,line width=5.6pt,line cap=butt] (\xx,\yy)--(219,\yy);
  \draw (9,\yy)--(281,\yy);
}
\draw (9,143)--(281,143);
\draw (17,139.8)--(21,146.2);
\node[hint,text=black] at (24,148) {8};
\draw[gate] (30,136) rectangle (44,246.8);
\draw[gate,fill=sky!10,draw=cblue] (51,136) rectangle (69,246.8);
\draw[gate,fill=sky!10,draw=cblue] (219,136) rectangle (239,246.8);
\node at (37,191) {$I$};
\node[rotate=90,text=black] at (60,191) {Convert};
\node[rotate=90,text=black] at (229,191) {Undo conversion};
\foreach \r in {0,...,6}{
 \pgfmathsetmacro{\yy}{240-13.3*\r}
 \pgfmathsetmacro{\xx}{79+20*\r}
 \draw[gate,fill=white] (\xx-7.1,\yy-5.9) rectangle (\xx+7.1,\yy+5.9);
 \node at (\xx,\yy) {$\bar H$};
 \node[font=\bepsmall,text=black] at (212.5,\yy+5.0) {\the\numexpr\r+1\relax};
}
\draw[gate,fill=cblue,draw=deepblue] (131.9,194.2) rectangle (146.1,206.0);
\node[white] at (139,200.1) {$\bar H$};
\draw[lightdash,cblue,rounded corners=2pt] (130,151.9) rectangle (148,247.7);
\draw[slate,line width=.62pt] (150.3,247.7)--(150.3,152);
\draw[pointer,black] (132,132)--(139,150);
\draw[pointer,black] (157,132)--(150.3,150);
\node[text=black] at (130,126) {(i)};
\node[text=black] at (159,126) {(ii)};
\node at (60,126) {$n_{\mathrm{cv}}$ layers};
\node at (229,126) {$n_{\mathrm{cv}}$ layers};
\node[pnl] at (303,279) {(b)\quad Inside the fourth rotation};
\draw[rounded corners=5pt,draw=cblue,fill=sky!3,line width=.65pt]
    (311,206) rectangle (505,267);
\draw (321,254)--(495,254);
\foreach \y in {240,218}{\draw (321,\y)--(398.5,\y) (417.5,\y)--(495,\y);}
\foreach \x in {327,385,431,489}
  \foreach \y in {226.5,229.5,232.5}{\fill (\x,\y) circle (.55pt);}
\draw[gate,draw=cblue,fill=sky!12] (340,211) rectangle (368,261);
\draw[gate,draw=cblue,fill=sky!12] (448,211) rectangle (476,261);
\node[font=\bepmath] at (354,236) {$E_r^\dagger$};
\node[font=\bepmath] at (462,236) {$E_r$};
\draw[gate,fill=white] (399,247.4) rectangle (417,260.6);
\node at (408,254) {$H$};
\foreach \y in {240,218}{\node at (408,\y) {$\ket 0$};}
\foreach \y in {226.5,229.5,232.5}{\fill (408,\y) circle (.55pt);}
\node[text=cblue] at (408,197.5) {$2\ell_r+1$ layers};
\node[pnl] at (303,186) {(c)\quad Erasures at recovery};
\foreach \x/\i in {394/1,411/2,428/3,445/4,462/5,479/6,496/7}{
 \node[font=\bepsmall,text=black] at (\x,170) {\i};
 \foreach \y in {155,135}{
  \draw[draw=cgreen!62,fill=leaf!10,line width=.5pt] (\x-6.6,\y-6.6) rectangle (\x+6.6,\y+6.6);
  \fill (\x,\y) circle (1.76pt);
 }}
\foreach \x/\y in {445/155,445/135,462/135}{
 \draw[draw=crose,fill=blush!16,line width=.72pt] (\x-6.6,\y-6.6) rectangle (\x+6.6,\y+6.6);
 \draw[crose,line width=1.02pt] (\x-3,\y-3)--(\x+3,\y+3) (\x-3,\y+3)--(\x+3,\y-3);
}
\node[anchor=west,text=black] at (312,155) {(i)\quad Rotation 4};
\node[anchor=west,text=black] at (312,135) {(ii)\quad Junction 4--5};
\node[pnl] at (0,105) {(d)\quad One shift on $L$ slots};
\fill[black] (186,105) circle[radius=1.4pt];
\node[hint,text=black,anchor=west] at (191,105) {= one inner block $B_r$ (15 per slot)};
\node[anchor=east] at (506,105) {$S=\Pi\!\left(\bigotimes_{j=0}^{L-1} U_j\right)$};
\node[anchor=west,text=black] at (0,70) {Before};
\node[anchor=west,text=black] at (0,31) {After};
\foreach \x/\s/\c/\d in {76/0/cblue/crose,150/1/carbon/cblue,224/2/carbon/carbon,376/{L-2}/carbon/carbon,450/{L-1}/crose/carbon}{
  \bepSlot{\x}{70}{\c}
  \bepSlot{\x}{31}{\d}
  \node[text=\c] at (\x,87) {$V_{\s}\ket{\psi_{\s}}$};
}
\foreach \x/\s/\k/\c in {150/1/0/cblue,224/2/1/carbon,376/{L-2}/{L-3}/carbon,450/{L-1}/{L-2}/carbon}
 \node[text=\c] at (\x,14) {$V_{\s}\ket{\psi_{\k}}$};
\node[text=crose] at (76,14) {$V_0H\ket{\psi_{L-1}}$};
\foreach \y in {70,31}\node at (300,\y) {$\cdots$};
\foreach \x/\v/\unitlabel/\c in {76/150/{U_0=I}/cblue,150/224/U_1/carbon,224/300/U_2/carbon,300/376/{U_{L-3}}/carbon,376/450/{U_{L-2}}/carbon}{
 \draw[trace,\c] (\x+6,62)--(\v-6,39) node[pos=0.52,anchor=south west,xshift=1.5pt,yshift=1.2pt,text=\c] {$\unitlabel$};
}
\draw[trace,crose,rounded corners=6pt] (471,70)--(494,70)--(494,2)--(42,2)--(42,31)--(53,31);
\node[fill=white,inner xsep=5pt,text=crose] at (268,2) {Return to slot 0 via $U_{L-1}$};
\end{tikzpicture}}
\caption{\label{fig:cycle}\textbf{A protected Hadamard circuit stored in space.}
(a) Between conversions, each numbered wire is one Steane position
encoded by $B_r$, and the bottom bus carries the other eight blocks.
The seven encoded Hadamards run in sequence. Blue shading marks
completed rotations, and (i) and (ii) mark the boundaries analyzed in
(c). (b) Only the active block is decoded, and the physical $H$ acts on
its data wire. (c) The recovery discards position 4 inside its rotation
(i) and both 4 and 5 at their common boundary (ii), where crosses mark
known erasures. (d) Each parallelogram is one slot, and each dot one of
its 15 inner blocks $B_r$. One shift advances every slot by one layer,
and only the input returning to slot 0 (pink) acquires a Hadamard.
Product inputs are shown, and linearity fixes the action on all
inputs.}
\end{figure*}

Partial answers are known for finite codes. Yoder et al.
constructed universal gates on small stabilizer codes by inserting
rounds of error correction between the steps of a nontransversal
gate~\cite{Yoder2016}. Dua
et al. showed that if the partition into parts may change from
one generator to the next, finite CSS codes such as $[[37,1,7]]$ and
$[[59,1,9]]$ admit universal sets of depth one
layers~\cite{Dua2026}. Lu and Liu showed that a finite set of shallow
logical actions can already generate a dense
group~\cite{LuLiu2026}. In both cases the number of faulty parts that
each layer tolerates stays bounded as the code changes. We look instead
for a family in which this number grows with the code, so that every
generator stays protected as the distance increases.

Our construction builds on concatenated
codes~\cite{KnillLaflamme1996,JochymLaflamme2014,Nikahd2017} and code
conversion~\cite{Anderson2014}. The idea
is to lay out a protected Hadamard circuit in space rather than in
time. If the circuit is paused after each of its layers, the encoding
at each pause defines a slot, and we let every slot hold its own
independent logical qubit. One generator, the shift, applies a layer
of the circuit to every slot at once and moves each qubit to the slot
that expects its new encoding, and the qubit that wraps around from the
last slot to the first has acquired a Hadamard [Fig.~\ref{fig:cycle}].
Together with a transversal phase gate and a transversal CNOT, the
shift generates a dense group. We also give a variant in which all
five generators are layers of depth one.

\paragraph*{Contributions and layout.}
We find that such gates exist at every code size, but at a price.
Section~\ref{sec:model} fixes the noise model.
Section~\ref{sec:construction} constructs a code family on which three
generators, each spreading a fault to at most two qubits, are
universal at every size. Section~\ref{sec:converse} proves a converse
that extends the Eastin--Knill restriction quantitatively. When no
spreading across
error detecting parts is permitted (part spread $s_{\mathcal B}=1$, or
wire spread $s=1$ for single qubit parts), every stabilizer code with
distance greater than one has fractional disjointness above one and is
ruled out. At fixed wire spread $s>1$, dense generation becomes
possible, but the obstruction survives as logarithmic lower bounds on
both the logical width, $k\ge(\log_s\dmin-1)/2$, and the worst case
call count for addressed single qubit $\pi/4$ rotations,
$\tau_\epsilon\ge\log_s\dmin-1$, where $\dmin$ measures how many
representatives of a logical Pauli operator can be packed with little
overlap~\cite{JochymKubicaYoder2018,BostanciKubica2021}.
Section~\ref{sec:matching} shows that our family attains both
scalings, and Sec.~\ref{sec:geometry} bounds the disjointness from
below in terms of the distance for codes with geometrically local
checks. Our construction clarifies the scope of the obstruction based on
disjointness of Webster et al.~\cite{Webster2022}: their
single generator restriction remains valid, while extending it to
arbitrarily long products requires additional control over the logical
operators encountered along the computation
(Sec.~\ref{sec:discussion}). Table~\ref{tab:results} in Appendix~\ref{app:summary} lists
the results together with the assumptions under which each holds.

\section{Noise, spread, and logical width}\label{sec:model}

We start by defining a call, the logical width, and the spread of a
gate. We then show how spread controls the noise that reaches the next
recovery. Finally, we introduce two costs of a logical Pauli operator,
its weight and its occupation, on which the lower bounds of the later
sections rest.

\subsection{Calls and their logical action}

Let $\cC$ be the codespace of an $[[N,k,d]]$ qubit stabilizer
code~\cite{Gottesman1996}
with $k\ge1$. We call $k$, the number of logical qubits per code block,
the \emph{logical width}. Because gates may act jointly on several blocks, we work
with $m\ge1$ identical copies and refer to the $mN$ physical qubits as
wires. A \emph{call} is one application of a unitary $U$ on these
wires that preserves the codespace, $U\cC^{\otimes m}=\cC^{\otimes m}$.
If $V$ is the encoding isometry of the register, the logical action
$\bar U$ of the call is defined by $UV=V\bar U$. All $mk$ logical
qubits are free inputs: we make no assumption about their state or
their entanglement with an external reference, and in particular no
logical ancillas are prepared in fixed states.

A set of such unitaries is universal if, at each code size, their
logical actions generate a dense subgroup of $\PU(2^{mk})$.
Equivalently, for every size, every target unitary on the $mk$ logical
qubits and every $\epsilon>0$, some finite product of calls, which we
call a word, approximates the target up to a global phase within
$\epsilon$. We measure distances between channels by the diamond
distance $\frac{1}{2}\|\cdot\|_\diamond$. The length of the word may
depend on the size, the target and $\epsilon$. Ideal recovery between
calls acts as the identity on the codespace and therefore does not
change the generated group.

To quantify how far a call spreads errors, let $\mathcal M_i$ be the
algebra of all operators on input wire $i$, tensored with the identity
on the other wires. The \emph{forward cone} $\cK_i$ of $i$ under $U$ is
the smallest set of output wires that supports $U\mathcal M_i
U^\dagger$. We use two sizes, the forward spread $s$ and the backward
spread $b$,
\begin{equation}
 s=\max_{U,i}|\cK_i|,\qquad
 b=\max_{U,y}|\{i:y\in \cK_i\}|.
 \label{eq:cones}
\end{equation}
The backward spread is the largest forward cone of an adjoint
$U^\dagger$: an output $y$ lies outside $\cK_i$ exactly when every
operator in $U\mathcal M_i U^\dagger$ commutes with $\mathcal M_y$, and
conjugating back by $U^\dagger$ exchanges the roles of $i$ and $y$.
Cones are computed on the full physical Hilbert space, not only on the
codespace. A permutation of the wires has $s=b=1$ no matter how far it
moves them.

\subsection{Propagation before recovery}

The spreads $s$ and $b$ are properties of the gate alone. We now ask
what they imply when the incoming qubits are noisy.

We model input faults by local stochastic
noise~\cite{AliferisGottesmanPreskill2006,Gottesman2014}. A random set $F$ of
input wires is local stochastic at rate $p$ if
\begin{equation}
 \Pr[A\subseteq F]\le p^{|A|}
 \label{eq:ls}
\end{equation}
for every fixed set $A$. Conditioned on $F$, the fault may be any
quantum channel acting jointly on the wires in $F$, so faults on
different wires can be arbitrarily correlated, and we only require that
$F$ be drawn independently of the logical input. When the gate itself
is ideal, an input Kraus operator $K$ becomes the output error
$UKU^\dagger$. We bound the support of this error as it stands before
recovery, without reducing it modulo stabilizers.

Both cone sizes enter the support criterion for noise
preservation~\cite{Webster2022}. A covering argument shows that the
output errors are again local stochastic, with rate
\begin{equation}
 q=(bp)^{1/s},\qquad bp<1 .
 \label{eq:noise}
\end{equation}
To see this, expand each $K$ in products of single wire Paulis. Every
conjugated term is supported in $G=\bigcup_{i\in F}\cK_i$, so it
suffices to bound the probability that $G$ covers a given nonempty set
$\cY$ of outputs. We order the elements of $\cY$ and build a list of
inputs step by step: at each step we take the first output not yet
covered by the cones of the listed inputs and branch over its at most
$b$ predecessors. Each new input differs from those already listed,
and a list of fewer than $\zeta=\lceil|\cY|/s\rceil$ inputs covers
fewer than $|\cY|$ outputs, so we stop each branch after $\zeta$ steps.

If $\cY\subseteq G$, at least one of the at most $b^\zeta$ branches
consists entirely of faulty inputs. Since each branch fixes its set of
$\zeta$ inputs in advance, Eq.~\eqref{eq:ls} applies to every branch
separately, and a union bound gives
\begin{equation}
 \Pr[\cY\subseteq G]\le b^\zeta p^\zeta\le q^{|\cY|} .
\end{equation}
Fixing the branches in advance avoids conditioning later faults on
earlier choices. The bound is tight for a single CNOT. If, with
probability $p$ each, we apply either $X$ to the control or $Z$ to the
target, both outputs are hit in either case, so any valid rate must
satisfy $q^2\ge2p$.

Conversely, Appendix~\ref{app:paulis} shows that any output rate
$f(p)$ that is independent of the code size and tends to zero with
$p$ forces both cone sizes to be bounded. The converse results of
Sec.~\ref{sec:converse} use only the forward spread $s$.

\subsection{Two costs of a Pauli class}

Spread limits how far a physical error travels. To see how it also
limits the logical action of a gate, we need to measure how costly each
logical Pauli operator is to support on the physical qubits.

Logical Pauli operators on one block, taken modulo phase, form the
binary space $\cP=\FF^{2k}$. We write $P+Q$ for their product modulo
phase and use Hermitian representatives whenever a matrix is needed.
A prime marks a physical representative, so $P'$ is a physical Pauli
whose logical class is $P$, where two representatives of the same class
differ by a stabilizer up to phase. We assign two costs to each class,
\begin{align}
 w(P)&=\min_{P'}|\supp(P')|, \label{eq:costs}\\
 a(P)&=\min_\mu\max_i\Pr_{P'\sim\mu}[i\in\supp(P')],\nonumber
\end{align}
where $\mu$ ranges over probability distributions on the
representatives of $P$. The weight $w(P)$ is the size of the smallest
representative. The occupation $a(P)$ is the smallest probability with
which the most heavily used wire can be occupied when a representative
is drawn at random. Both costs vanish for the identity. For $P\ne0$
we call $\delta(P)=1/a(P)$ the fractional disjointness of $P$. We
write $d=\min w(P)$ and $w_{\max}=\max w(P)$, and $\dmin$ and $\dmax$
for the minimum and maximum of $\delta(P)$, all over nonidentity
classes. Summing the occupations of all wires gives
$w(P)\delta(P)\le N$.

Disjointness is often defined with distinct representatives rather
than distributions, and the difference matters in
Sec.~\ref{sec:discussion}. Let $M_c(P)$ be the largest number of
\emph{distinct} representatives of $P$ such that no wire occurs in more
than $c$ of them. With single wires as parts, the common cap
disjointness of Ref.~\cite{JochymKubicaYoder2018} is
\begin{equation}
 \Delta=\max_{c\in\mathbb N_{>0}}\ \min_{P\ne0}\frac{M_c(P)}{c}
 \ \le\ \dmin .
 \label{eq:distinct}
\end{equation}
The inequality follows by sampling uniformly from an optimal packing.
The fractional quantity $\dmin$ is instead the value of a packing
linear program in which repeated representatives are allowed once
denominators are cleared~\cite{BostanciKubica2021}. A distribution
simply merges coincident representatives into one weight. Both
explicit packings in this paper use distinct representatives with a
cap common to all classes at a given size, so they bound $\Delta$ as
well as $\dmin$.

\section{A cyclic register of protected encodings}\label{sec:construction}

The 15 qubit Reed--Muller code has a transversal $T$
gate~\cite{KnillLaflammeZurek1996,Anderson2014} and the
Steane code has a transversal Hadamard, but neither code has both. A
circuit can convert one encoding into the other and back, but its
intermediate encodings differ from the original code, so its layers
are not gates of one fixed code. We remove this obstacle by storing
every intermediate encoding at once, each with its own logical qubit.
The following theorem states what this achieves.

\begin{result}[Universal cyclic register]\label{thm:cyclic}
For every integer $r\ge1$ there is a stabilizer code with
\begin{equation}
 k=L=\Theta(r),\qquad N=15^{r+1}L,\qquad
 3^r\le d\le3^{r+1},
 \label{eq:parameters}
\end{equation}
together with three unitaries preserving the codespace with $s,b\le2$.
Their logical actions are a cyclic shift of the $L$ logical qubits
with a Hadamard on the qubit that wraps around, a $T$ gate on slot
zero, and a CNOT from slot zero to slot one, and they generate a dense
subgroup of $\PU(2^L)$. The same holds for a set of five generators,
each a depth one layer of gates on disjoint parts of at most four
wires, with the same cone bounds and with partition distance at least
$3^r$ in every layer. For either generating set, (i) for $p<1/2$ each
call maps local stochastic input noise of rate $p$ to rate at most
$\sqrt{2p}$ before recovery, (ii) a fixed ideal recovery at each size
makes the logical error per call vanish as $r\to\infty$ for
$p<1/210$, and (iii) approximating $H_0$ to diamond error below $1/2$
requires at least $(r+1)\log_2(7/3)$ calls, while $O(r)$ calls
implement it exactly.
\end{result}

\emph{Proof of Theorem~\ref{thm:cyclic}.}---The proof assembles the protocol one component at a time.
Section~\ref{sec:circuit} turns any suitable circuit into a code and a
shift generator, and Sec.~\ref{sec:path} supplies the Hadamard circuit.
Section~\ref{sec:erased} shows that every stage of this circuit is
protected and bounds the distance. Section~\ref{sec:dense} adds the
$T$ and CNOT generators and proves density. Sections~\ref{sec:trees}
and~\ref{sec:recovery} bound the error propagation and the logical
error after recovery, and Sec.~\ref{sec:parts} extends the protection
to faults on whole gates. Section~\ref{sec:addressed} proves the lower
bound on the number of calls for an addressed Hadamard.

\subsection{From a circuit to a code}\label{sec:circuit}

We first describe the construction for an arbitrary circuit and then
specialize. Let $V_0$ encode one qubit, and let a circuit with layers
$U_0,\ldots,U_{L-1}$ implement a logical Hadamard on this encoding.
The isometries at the layer boundaries are
\begin{equation}
 V_{j+1}=U_j V_j,\qquad V_L=V_0 H .
 \label{eq:path}
\end{equation}
After part of the circuit has been applied, the image of $V_j$ need
not coincide with the original codespace. We therefore give each
boundary $j$ with $0\le j<L$ its own slot, encoded by $V_j$, and define
the encoding of the register and one call of the shift as
\begin{equation}
 V=\bigotimes_{j=0}^{L-1}V_j,\qquad
 S=\Pi\left(\bigotimes_{j=0}^{L-1}U_j\right),
 \label{eq:shift}
\end{equation}
where $\Pi$ moves the contents of slot $j$ to slot $j+1\bmod L$. A
qubit leaving the last slot re-enters slot zero with its logical frame
rotated by $H$, so that $SV=V\bar S$ with
\begin{equation}
 \bar S\ket{x_0,\ldots,x_{L-1}}=
 H\ket{x_{L-1}}\otimes\ket{x_0,\ldots,x_{L-2}} .
 \label{eq:logicalshift}
\end{equation}
Since this identity holds on a basis, it holds for all inputs,
including inputs entangled across slots or with a reference. Every
call therefore starts and ends in the same product code, and one fixed
recovery map can be used after every call [Fig.~\ref{fig:cycle}(d)].

For this to give a useful code, the circuit must satisfy two
conditions. Every boundary encoding, including those at which part of
a block has been decoded, must still protect its logical qubit, and
the initial encoding must admit a non-Clifford gate and an entangling
gate between two slots.

\subsection{A protected path for the Hadamard}\label{sec:path}

The choice of circuit is the central step of the protocol, because it
must meet both conditions at once. The Reed--Muller code supplies the
non-Clifford gate, but a bitwise Hadamard does not preserve it, so
some block must be opened to apply the Hadamard. We open only one inner
block at a time, while an outer Steane code protects the logical qubit
against the loss of that block. Section~\ref{sec:erased} makes this
protection precise.

Let $B_r$ denote the 15 qubit quantum Reed--Muller code concatenated
$r$ times, with $B_0$ the identity. It has length $n=15^r$, and its
pure $X$ and $Z$ distances are $7^r$ and $3^r$, respectively. With
$T=\operatorname{diag}(1,e^{i\pi/4})$, bitwise $T$ implements the
logical gate $T^{(-1)^r}$, and pairwise CNOT between two blocks
implements a logical CNOT. We write $E_r$ for a unitary Clifford
encoder of $B_r$ built from layers of disjoint one and two wire gates,
with depth $\ell_r=\Theta(r)$. Appendix~\ref{app:encoding} gives the
seed identities and an explicit encoder.

Each slot consists of 15 inner blocks $B_r$. The circuit starts from
the 15 qubit code on their logical wires, so that $V_0=B_{r+1}$. Its
first layer is the identity, $U_0=I$, which creates a second slot with
$V_1=V_0$ and thus makes a transversal CNOT between slots zero and one
available. A fixed binary change of basis on the 15 outer coordinates
then moves the logical qubit into the seven qubit Steane
code~\cite{Steane1996} and leaves one of the remaining coordinates in
$\ket{+}$ and the other seven in $\ket{0}$. This change consists of
$\ncv$ outer CNOTs, each implemented as a full layer of $n$ pairwise
physical CNOTs, and no slot boundary falls inside such a layer.

Because the Steane code has a transversal Hadamard, it suffices to
apply a logical Hadamard to each of the seven inner blocks that carry
Steane positions. We do so one block at a time: the selected block is
decoded by $E_r^\dagger$, a physical $H$ acts on its data wire, and
$E_r$ re-encodes it [Figs.~\ref{fig:cycle}(a) and \ref{fig:cycle}(b)]. Each elementary layer
of these circuits ends at a slot boundary. After all seven rotations
the $\ncv$ outer CNOTs are undone in reverse order. This realizes
Eq.~\eqref{eq:path} with
\begin{equation}
 L=1+2\ncv+7(2\ell_r+1).
 \label{eq:length}
\end{equation}
Every step is a Clifford operation, so every boundary encoding is a
stabilizer code. The count in Eq.~\eqref{eq:parameters} includes the
extra slot used for the CNOT and the blocks held in fixed states.

\subsection{Choosing erasures at a circuit boundary}\label{sec:erased}

The path above leaves one inner block exposed during every rotation.
We now show that the outer Steane code compensates for this at every
boundary, which also fixes the distance of the register up to a
constant factor.

While a block is being rotated it is only partly encoded, but its
position is known from the slot label, so the recovery can treat it as
an erased Steane position. To obtain a single recovery that works
whether data move forward or backward along the path, as they do in
the depth one variant of Sec.~\ref{sec:trees}, we also discard
\emph{both} blocks at the boundary between two successive rotations,
even though both are fully encoded at that point
[Fig.~\ref{fig:cycle}(c)].

Formally, we mark every step of a rotation, from its first decoding
layer to its last encoding layer, with the position being rotated, and
leave all other steps unmarked. The erasure set $\mathcal E_j$ of slot
$j$ consists of the distinct marks on its incoming and outgoing steps.
It therefore contains one position inside a rotation, two at a
junction between rotations, and none outside the rotation sequence.
Blocks outside $\mathcal E_j$ are called \emph{retained}.

Whenever $\mathcal E_j$ is nonempty, the outer data are held in the
Steane code, up to known single qubit frame changes and the local
encodings of the positions. Since the Steane code has distance three,
any two known positions can be corrected as erasures. This yields a
simple detection criterion. Let $\beta$ range over the retained inner
blocks of all slots. Then, for every operator $O_A$ supported on a set
$A$ of physical wires,
\begin{equation}
 \max_\beta |A\cap \beta|<3^r\quad\Longrightarrow\quad
 V^\dagger O_A V\propto I .
 \label{eq:tree-detect}
\end{equation}
To see this, expand $O_A$ in Pauli operators. On each retained block,
every Pauli term compresses to a scalar, possibly zero. On the
discarded blocks a term can act as an arbitrary operator on at most two
Steane positions per slot, which again compresses to a scalar. When no
block is erased, the compressions on the inner blocks already suffice.
In particular $d\ge3^r$, and the logical $Z$ of weight $3^{r+1}$ in
slot zero gives the upper bound in Eq.~\eqref{eq:parameters}.

\subsection{Generating all logical unitaries}\label{sec:dense}

The shift alone generates only a finite cyclic group. To reach every
logical unitary we combine it with a non-Clifford gate and an
entangling gate, both of which are transversal on the first two slots.

The other two generators are bitwise $T^{(-1)^{r+1}}$ on slot zero and
pairwise CNOT from slot zero to slot one, with logical actions $T_0$
and $C_{01}$. Each of the three generators is a layer of disjoint one
and two wire gates, followed in the case of the shift by a permutation
of wires, so both cone sizes are at most two. With unrestricted
connectivity the permutation takes two layers of swaps
(Appendix~\ref{app:compilation}).

After $L$ shifts every qubit has wrapped around exactly once, so
$\bar S^L=H^{\otimes L}$ and therefore
\begin{equation}
 T_0^2\,\bar S^L\, T_0^2\,\bar S^L\, T_0^2=e^{i\pi/4} H_0 .
 \label{eq:isolate}
\end{equation}
On every spectator the two Hadamards cancel, and on slot zero the
identity follows by multiplying out $\operatorname{diag}(1,i)$ and $H$.
Because $\bar S^{2L}=I$, every inverse shift needed below is a positive
power of $\bar S$.

Conjugating $T_0$ and $H_0$ by $\bar S^j$ with $0\le j<L$ moves them to
slot $j$ without a wrap, so their logical frame is unchanged.
Conjugating $C_{01}$ by $\bar S^j$ with $0\le j<L-1$ gives every CNOT
between neighboring slots, and Hadamards on both ends reverse its
direction. These Clifford and $T$ gates generate a dense projective
group on the full register~\cite{Boykin2000}. Appendix~\ref{app:compilation} gives a
direct proof of density and describes the depth one variant. None of
the spectators in Eq.~\eqref{eq:isolate} needs to be initialized.

\begin{figure*}[t]
\centering
\resizebox{.995\textwidth}{!}{\input{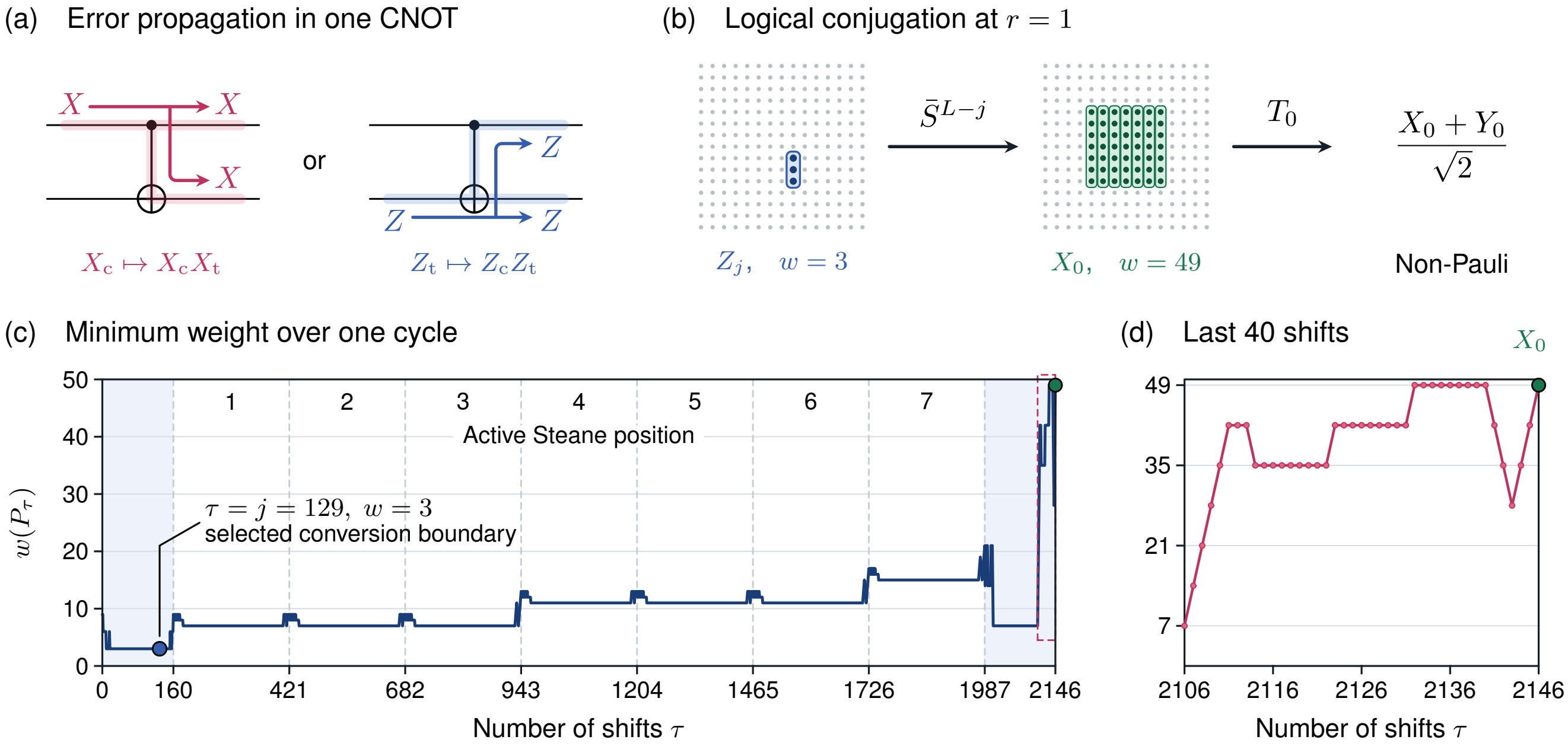}
\begin{tikzpicture}[bep]
\path[use as bounding box] (0,0) rectangle (508,242);
\node[pnl] at (0,236) {(a)\quad Error propagation in one CNOT};
\foreach \x in {14,119}{
  \draw (\x,202)--(\x+69,202) (\x,178)--(\x+69,178);
  \bepCX{\x+34}{202}{178}
}
\draw[blush,line width=3.4pt,opacity=.23] (20,202)--(77,202) (48,200)--(48,178)--(77,178);
\draw[crose,trace] (28,208)--(67,208);
\draw[crose,trace,rounded corners=2pt] (54,208)--(54,184)--(67,184);
\foreach \x/\y in {22/209,73/209,73/185}\node[crose,font=\bepmath] at (\x,\y) {$X$};
\draw[sky,line width=3.4pt,opacity=.24] (125,178)--(182,178) (153,178)--(153,202)--(182,202);
\draw[cblue,trace] (133,172)--(172,172);
\draw[cblue,trace,rounded corners=2pt] (160,172)--(160,196)--(172,196);
\foreach \x/\y in {127/171,178/171,178/195}\node[cblue,font=\bepmath] at (\x,\y) {$Z$};
\node at (101,190) {or};
\node[text=crose] at (48,157) {$X_{\mathrm{c}}\mapsto X_{\mathrm{c}} X_{\mathrm{t}}$};
\node[text=cblue] at (153,157) {$Z_{\mathrm{t}}\mapsto Z_{\mathrm{c}} Z_{\mathrm{t}}$};
\node[pnl] at (214,236) {(b)\quad Logical conjugation at $r=1$};
\foreach \xx in {253,365}{
 \begin{scope}[shift={(\xx,195)},x=3.75pt,y=3.75pt]
  \foreach \i in {-7,...,7}{\foreach \v in {-7,...,7}{\fill[slate!38] (\i,\v) circle (.69pt);}}
 \end{scope}}
\begin{scope}[shift={(253,195)},x=3.75pt,y=3.75pt]
 \filldraw[draw=cblue,fill=sky!22,rounded corners=1.5pt,line width=.65pt] (.42,-3.57) rectangle (1.58,-.43);
 \foreach \i in {-3,-2,-1}{\fill[deepblue] (1,\i) circle(1.17pt);}
\end{scope}
\begin{scope}[shift={(365,195)},x=3.75pt,y=3.75pt]
 \foreach \i in {-3,...,3}{
   \filldraw[fill=leaf!22,draw=cgreen,line width=.42pt,rounded corners=1.1pt] (\i-.46,-3.54) rectangle (\i+.46,3.54);
   \foreach \v in {-3,...,3}{\fill[cgreen!70!black] (\i,\v) circle (.95pt);}}
\end{scope}
\draw[trace,carbon] (288,195)--(330,195);
\node[font=\bepmath] at (309,206) {$\bar S^{L-j}$};
\draw[trace,carbon] (400,195)--(432,195);
\node[font=\bepmath] at (416,206) {$T_0$};
\node[font=\bepmath] at (471,195) {$\displaystyle\frac{X_0+Y_0}{\sqrt{2}}$};
\node[cblue] at (253,157) {$Z_j$,\quad $w=3$};
\node[cgreen] at (365,157) {$X_0$,\quad $w=49$};
\node at (471,157) {Non-Pauli};
\node[pnl] at (0,134) {(c)\quad Minimum weight over one cycle};
\node[pnl] at (363,134) {(d)\quad Last 40 shifts};
\begin{scope}[shift={(32,26)}]
 \begin{scope}[x=.1444548pt,y=1.865pt]
  \fill[sky!10] (0,0) rectangle (160,50);
  \fill[sky!10] (1987,0) rectangle (2146,50);
  \foreach \y in {10,20,30,40}{\draw[guide,draw=ghost!65] (0,\y)--(2146,\y);}
  \foreach \i in {0,...,7}{
    \draw[lightdash,ghost] (160+261*\i,0)--(160+261*\i,50);}
  \foreach \i in {1,...,7}{
    \node[hint,text=black] at (29.5+261*\i,46.2) {\i};}
  \node[hint,text=black,fill=white,inner xsep=3pt] at (1073,40) {Active Steane position};
  \draw[deepblue,line width=.94pt] plot coordinates {\bepTrace};
  \draw[lightdash,crose] (2106,4.5) rectangle (2146,50.8);
  \foreach \y in {0,10,...,50}{
   \draw[axis] (0,\y)--++(-2.4pt,0) node[anchor=east,xshift=-2pt,font=\bepsmall] {\y};}
  \foreach \x in {0,160,421,682,943,1204,1465,1726,1987,2146}{
   \draw[axis] (\x,0)--++(0,-2.4pt) node[below=2.6pt,font=\bepsmall] {\x};}
  \draw[axis] (0,0) rectangle (2146,50);
  \filldraw[fill=cblue,draw=black,line width=.55pt] (129,3) circle (2.25pt);
  \filldraw[fill=cgreen,draw=black,line width=.55pt] (2146,49) circle (2.15pt);
  \draw[black,line width=.6pt] (129,5.2)--(129,21)--(219,25);
  \node[anchor=west,text=black,inner sep=1.6pt,align=left] at (220,25) {$\tau=j=129,\; w=3$\\[-1.5pt]{\bepsmall selected conversion boundary}};
 \end{scope}
 \node[rotate=90] at (-26,46.6) {$w(P_\tau)$};
 \node at (155,-20) {Number of shifts $\tau$};
\end{scope}
\begin{scope}[shift={(384,26)}]
 \begin{scope}[x=2.88pt,y=1.865pt]
 \foreach \y in {7,21,35,49}{
  \draw[guide,draw=ghost!65] (0,\y)--(40,\y);
  \draw[axis] (0,\y)--++(-2.4pt,0) node[anchor=east,xshift=-2pt,font=\bepsmall] {\y};}
 \foreach \x/\lab in {0/2106,10/2116,20/2126,30/2136,40/2146}{
  \draw[axis] (\x,0)--++(0,-2.4pt) node[below=2.6pt,font=\bepsmall] {\lab};}
 \draw[axis] (0,0) rectangle (40,50);
 \draw[crose,line width=.85pt] plot[mark=*,mark size=.88pt,mark options={draw=crose,fill=blush,line width=.35pt}] coordinates {\bepDetail};
 \filldraw[fill=cgreen,draw=black,line width=.55pt] (40,49) circle (2.15pt);
 \node[text=cgreen,anchor=east] at (41,56.8) {$X_0$};
 \end{scope}
 \node at (57.6,-20) {Number of shifts $\tau$};
\end{scope}
\end{tikzpicture}}
\caption{\label{fig:spread}\textbf{Physical error propagation in one call and logical evolution over many calls.}
(a) A physical CNOT copies an $X$ fault on the control, or a $Z$ fault
on the target, onto both outputs. If the two faults are mutually
exclusive, each with probability $p$, the output rate must obey
$q^2\ge2p$. (b) Minimum weight representatives at $r=1$, with one dot
per physical wire and one column per inner block. At the selected
conversion boundary $j$, $Z_j$ occupies three wires of a single inner
block. After $L-j$ shifts, $X_0$ occupies seven wires in each of seven
blocks. Block order and positions within each block are rearranged for
display. The phase gate then takes the operator outside the Pauli
group. (c) Minimum weight of $P_\tau=\bar S^\tau Z_0\bar S^{-\tau}$,
minimized over all representatives anew at every boundary $\tau$. The
marker at $\tau=j=129$ is the conversion boundary of (b). Shading marks
the two conversions and the initial idle step. (d) The last 40 shifts,
ending at $X_0$ just before the phase gate. Panels (b)--(d) follow
logical operators, and no faults are injected.}
\end{figure*}

\subsection{Error propagation within one inner block}
\label{sec:trees}

Universality is a statement about ideal gates. It remains to show that
the generators keep errors under control when their inputs are noisy.
We first follow the errors through one call and turn to the recovery in
Sec.~\ref{sec:recovery}.

Since a physical CNOT can spread a single fault to both of its outputs,
the global rate $\sqrt{2p}$ from Eq.~\eqref{eq:noise} cannot be
improved [Fig.~\ref{fig:spread}(a)]. What matters for recovery,
however, is how many hits land \emph{in the same retained block}, and
here the construction does better. For every retained output block
$\beta$,
\begin{equation}
 |\cK_i\cap \beta|\le1\quad\text{for every input }i .
 \label{eq:one-leaf}
\end{equation}
The bitwise phase acts on single wires, the logical CNOT pairs wires in
different slots, and each conversion CNOT pairs wires in different
inner blocks of the same slot. Only a rotation step couples two wires
of one inner block, and that block is discarded at both ends of the
step. Routing preserves the block labels within a slot.

In the depth one variant the shift is replaced by three layers of
exchanges on matchings of edges, each layer being a separate
generator. Across edge $(j,j+1)$ the generator applies $U_j$ and
$U_j^\dagger$ to the two slots and then exchanges them, so an input
moves in only one direction per call. Because a junction carries both
marks, Eq.~\eqref{eq:one-leaf} holds for either direction of arrival
with the same recovery. Appendix~\ref{app:compilation} gives the native
gates and the proof of universality.

Let $G$ again be the union of the cones of the faulty inputs. By
Eq.~\eqref{eq:one-leaf}, distinct outputs $y$ in a set
$\cY\subseteq\beta$ have disjoint sets of predecessors, each of size at
most two. Covering $\cY$ therefore requires $|\cY|$ distinct faulty
inputs, which can be chosen in at most $2^{|\cY|}$ ways, and
Eq.~\eqref{eq:ls} gives
\begin{equation}
 \Pr[\cY\subseteq G]\le(2p)^{|\cY|},\qquad \cY\subseteq \beta .
 \label{eq:tree-rate}
\end{equation}
Hits in different blocks may still be correlated, but the recovery
bound below uses a union bound over blocks and does not need
independence.

\subsection{Recovery and the logical error bound}\label{sec:recovery}

Equation~\eqref{eq:tree-rate} limits how faults accumulate within one
retained block. We now specify the recovery and convert this limit into
a bound on the logical error.

The recovery for slot $j$ discards the blocks in $\mathcal E_j$,
decodes each retained block recursively, and undoes any completed
rotations on the surviving Steane positions. It then corrects the known
erasures or, outside the rotation sequence, inverts the current outer
encoding, and finally re-encodes the result with $V_j$. The whole
procedure is determined by the slot label. Appendix~\ref{app:encoding}
shows that it also corrects joint errors that couple retained and
discarded blocks.

To bound the failure probability, call a leaf of a retained block bad
if it is hit, and call a parent bad if at least two of its children
are bad. Recovery is exact whenever the root is good. A bad root
requires a binary tree of $2^r$ distinct hit leaves, and at each of its
$2^r-1$ internal nodes the two bad children can be chosen in at most
$\binom{15}{2}=105$ ways. If every set $\cY$ of leaves in one block is
hit with probability at most $q^{|\cY|}$, a union bound over trees and
over the at most $15L$ roots gives
\begin{equation}
 p_{\mathrm{bad}}\le\frac{15L}{105}(105q)^{2^r}.
 \label{eq:bad}
\end{equation}
For storage this requires $q<1/105$. For a call, inserting the global
rate $q=\sqrt{2p}$ would require $p<1/22050$, but
Eq.~\eqref{eq:tree-rate} allows $q=2p$ within each tree, which gives
\begin{equation}
 p_{\mathrm{bad}}\le\frac{15L}{105}(210p)^{2^r}.
 \label{eq:call-error}
\end{equation}
The logical diamond error after recovery is at most $p_{\mathrm{bad}}$.
For any fixed $p<1/210$ it vanishes as $r$ grows, even after summing
over polynomially many calls in $n=15^r$. This is a sufficient
condition for input noise in a model with ideal gates, routing and
recovery, not a circuit level threshold.

\subsection{Faults on whole parts of a depth one layer}
\label{sec:parts}

The analysis so far counts faults on input wires. In the depth one
variant a fault inside a native four wire gate may also damage all four
of its wires. To account for this, let $\mathcal B$ be the partition of
the wires into the supports of the native gates of one layer, with idle
wires as singletons. The partition distance $d_{\mathrm{part}}(\cC,\mathcal
B)$ is the smallest number of parts whose union supports a nontrivial
logical Pauli~\cite{Dua2026}. For each of the five layers of
Appendix~\ref{app:compilation},
\begin{equation}
 3^r\le d_{\mathrm{part}}(\cC,\mathcal B)\le d .
 \label{eq:part}
\end{equation}

Equation~\eqref{eq:one-leaf} alone does not imply this, because a cone
occupies only two of the four wires of a part. An exchange, however,
groups a one or two wire gate of a step with its inverse on the
neighboring slot, and in each slot such a pair either joins different
inner blocks or lies in the rotation block that is discarded at that
endpoint. Every part therefore meets each retained block in at most one
wire, and the same is true for the phase and CNOT layers. Any union of
fewer than $3^r$ parts thus satisfies the hypothesis of
Eq.~\eqref{eq:tree-detect}, which gives the lower bound in
Eq.~\eqref{eq:part}. The upper bound holds because a logical operator
of weight $d$ meets at most $d$ parts.

Consequently an ideal recovery can correct arbitrary errors on up to
$\lfloor(3^r-1)/2\rfloor$ unknown parts of one layer, since the
product of two such errors meets each retained block in fewer than
$3^r$ wires, as the Knill--Laflamme conditions
require~\cite{KnillLaflamme1997}. This worst case guarantee needs a
decoder that uses the full distance of each retained block, whereas the
recursive decoder behind Eq.~\eqref{eq:bad} gives a probabilistic
guarantee instead.

That probabilistic guarantee also covers faults on whole parts. If the
faulty parts of a layer are drawn from a local stochastic distribution
of rate $p_{\mathrm{part}}$, with an arbitrary joint error on their output
wires, then each set $\cY$ of leaves in a retained block determines
$|\cY|$ distinct parts, and Eq.~\eqref{eq:bad} applies directly with
$q=p_{\mathrm{part}}$.

\subsection{The cost of an addressed Hadamard}\label{sec:addressed}

The preceding subsections bound the error of a single call but do not
say how many calls a useful gate requires. We finally show that
addressing a single qubit is costly. On slot zero
the minimum weights are $w(Z_0)=3^{r+1}$ and $w(X_0)=7^{r+1}$, and
representatives that extend into other slots cannot lower them.
Consider a word of $\tau$ ideal calls with logical action $\bar\Phi$.
Because the ideal intermediate states remain encoded, the recoveries
between calls can be omitted when analyzing $\bar\Phi$. Conjugating a
minimum representative of $Z_0$ by the word yields an operator
supported on at most $2^\tau3^{r+1}$ wires. If this number is smaller
than $7^{r+1}$, the physical Pauli expansion of the conjugated operator
contains no representative of $X_0$. After compression to the code,
every term that anticommutes with a check vanishes and every other term
is a logical Pauli, so orthogonality of the Paulis gives
\begin{equation}
 2^{-L}\Tr(X_0 \bar\Phi Z_0 \bar\Phi^\dagger)=0 .
 \label{eq:h-test}
\end{equation}
For $H_0$ the same coefficient equals one. Evaluating both channels on
the operator $Z_0/2^L$, which has unit trace norm, and testing against
the observable $X_0$, which has unit operator norm, shows that their diamond distance is at least $1/2$. An error strictly
below $1/2$ therefore requires
\begin{equation}
 \tau\ge(r+1)\log_2(7/3).
 \label{eq:word}
\end{equation}
Conversely, Eq.~\eqref{eq:isolate} implements $H_0$ exactly with
$2L+6$ calls, counting each $T_0^2$ as two applications of $T_0$, and
the depth one construction also needs only $O(L)$ calls
(Appendix~\ref{app:compilation}). This completes the proof of
Theorem~\ref{thm:cyclic}.\done

Figure~\ref{fig:spread}(c) tracks the minimum weight of
$\bar S^\tau Z_0\bar S^{-\tau}$ through a full cycle
$\bar S^L=H^{\otimes L}$ at $r=1$ ($L=2146$), and
Fig.~\ref{fig:spread}(d) zooms into the final 40 shifts approaching
$X_0$. To make a minimum weight Pauli visible along the way, we split
the outer conversion at a change of basis where the data occupy a
single inner block (Sec.~\ref{sec:axes}), reached after $j=129$
shifts. The minimum weight drops from 9 to 3 at that boundary and
climbs to 49 at $\tau=L$, where the subsequent phase gate $T_0$ takes
$X_0$ outside the Pauli group [Fig.~\ref{fig:spread}(b)]. Thus the
minimum logical weight rises and falls over the cycle even though no
single call spreads a fault to more than two wires.
Appendix~\ref{app:trace} gives the schedule and minimization
procedure.

\section{Logical width and the cost of control}\label{sec:converse}

The cyclic register uses $\Theta(r)$ logical qubits per block and
needs $\Theta(r)$ calls for an addressed Hadamard. We now ask when
such growth is forced for a general stabilizer code, bounding the
logical width in Secs.~\ref{sec:transfer}--\ref{sec:commutator} and
the number of calls in Sec.~\ref{sec:short}.

A single generator of small spread has limited ability to connect
logical Paulis of very different weights, whereas a long word can
bridge a large weight ratio by stepping through intermediate classes.
We show that the number of \emph{independent} intermediate classes
available on one block controls this mechanism, even when the gates
act jointly on many blocks.

\begin{result}[Width bound]\label{thm:width}
Consider a stabilizer code $\cC$ encoding $k\ge1$ qubits. Suppose
physical unitaries preserving $\cC^{\otimes m}$, each with forward
cones of size at most $s$, generate a dense projective group on all
$mk$ logical qubits for some $m\ge1$. The single block invariants obey
\begin{gather}
 \dmin\le s^{2k+1}, \qquad \dmax\le s^{4k},\label{eq:width}\\
 \max\left\{\frac{w_{\max}}{d},\frac{\dmax}{\dmin}\right\}
 \le \sum_{j=0}^{2k-1}s^j . \label{eq:ratios}
\end{gather}
The bounds are independent of $m$, the number of generators, and the
backward cone size.
\end{result}

In particular, a \emph{single} Pauli class whose fractional
disjointness diverges along a code family already excludes bounded
logical width at bounded spread, even if the least disjoint class
packs only a constant number of representatives. The bound depends
only on the codespace and the forward spread $s$. Its $s=1$ case rules
out universal single qubit gates and wire permutations whenever $d>1$,
and replacing physical wires by the parts of any fixed error detecting
partition recovers the Eastin--Knill theorem for stabilizer codes,
including multiblock transversal gates (Sec.~\ref{sec:commutator}).
At fixed wire spread $s>1$ the impossibility becomes a quantitative
constraint on the logical width.

\emph{Proof of Theorem~\ref{thm:width}.}---The proof proceeds in three
steps. Section~\ref{sec:transfer} bounds how far a single call can
change the weight and occupation of a logical Pauli.
Section~\ref{sec:gap} extends this constraint to words of arbitrary
length by showing that a large gap between the costs of successive
independent directions forces an invariant operator algebra, which
proves Eq.~\eqref{eq:ratios}. Section~\ref{sec:commutator} then
combines both costs in a group commutator to bound the disjointness
itself and establish Eq.~\eqref{eq:width}.

\subsection{Transfer in opposite directions}\label{sec:transfer}

We begin by asking which logical Paulis a single call can connect, and
find that weight and occupation are both controlled by the forward
spread $s$, but in opposite directions.

For any two logical Pauli labels $P,Q$ on the full $m$ block register,
consider the transfer coefficient
\begin{equation}
 \chi_U(Q,P)=2^{-mk}\Tr(Q\bar U P\bar U^\dagger).
 \label{eq:transfer}
\end{equation}
Because physical representatives of a tuple $P=(P_1,\ldots,P_m)$
factor across the $m$ identical blocks, the costs of
Eq.~\eqref{eq:costs} obey the product rules
\begin{equation}
 w(P)=\sum_{\omega=1}^m w(P_\omega),\qquad
 a(P)=\max_\omega a(P_\omega).
 \label{eq:product}
\end{equation}
For the occupation, taking the marginal on any single block gives the
lower bound $a(P)\ge a(P_\omega)$, while sampling optimal
single block representatives independently across blocks attains it.

We claim that whenever a call connects $P$ to $Q$,
\begin{equation}
 \chi_U(Q,P)\ne0\ \Longrightarrow\
 \begin{cases}
 w(Q)\le s\,w(P),\\
 a(P)\le s\,a(Q).
 \end{cases}
 \label{eq:transport}
\end{equation}
To see the weight inequality, observe that for \emph{every}
representative $P'$, the conjugate $UP'U^\dagger$ is supported on the
union of the forward cones $\cK_i$ over the occupied inputs
$i\in\supp(P')$. Expanding this operator in physical Paulis on that
union and compressing to the codespace turns each term into either
zero or a logical Pauli up to phase, so a nonzero coefficient on $Q$
requires at least one term representing $Q$. Choosing $P'$ of minimum
weight gives $w(Q)\le s\,w(P)$, generalizing the weight test in
Eq.~\eqref{eq:h-test} (see also the logical reach analysis of
Ref.~\cite{Holmes2026}).

For the occupation inequality, cyclicity of the trace gives
$\chi_{U^\dagger}(P,Q)=\chi_U(Q,P)$. We sample $Q'$ from a
distribution attaining $a(Q)$ and, for each draw, select one physical
Pauli representing $P$ from the expansion of $U^\dagger Q'U$. By
transposition of the influence relation, this representative can
occupy input wire $i$ only if $Q'$ intersects the forward cone
$\cK_i$, an event of probability at most $|\cK_i|a(Q)\le s\,a(Q)$.
The induced distribution on representatives of $P$ therefore yields
$a(P)\le s\,a(Q)$, with the inverse call still controlled by the
\emph{forward} spread $s$ [Fig.~\ref{fig:gap}(b)].

\subsection{A gap forces an invariant algebra}\label{sec:gap}

Equation~\eqref{eq:transport} constrains one call at a time, whereas a
long word can accumulate many factors of $s$. To constrain words of
arbitrary length, we look for a proper operator algebra that no
generator can leave.

For either cost $\kappa=w,a$, we define a nested family of binary
subspaces on one block together with its successive jump cutoffs
(repeating values when ties occur),
\begin{align}
 W_\kappa(\xi)&=\Span_{\FF}\{P\in\cP:\kappa(P)\le \xi\},\nonumber\\
 \theta_j(\kappa)&=\min\{\xi:\dim W_\kappa(\xi)\ge j\},\quad 1\le j\le2k .
 \label{eq:minima}
\end{align}
Each $\theta_j(\kappa)$ measures the cost of acquiring a $j$th
independent Pauli direction, even though combinations of directions
already acquired may themselves cost more than $\theta_j(\kappa)$.

\begin{figure}[tbp]
\centering
\resizebox{.985\columnwidth}{!}{\begin{tikzpicture}[bep]
\path[use as bounding box] (0,0) rectangle (244,253);
\begin{scope}[shift={(0,90)}]
\node[pnl] at (0,157) {(a)\quad Rank on one block};
\node[anchor=east] at (239,157) {$\dim W_\kappa(\xi)$};
\fill[sky!12] (78,79) rectangle (146,143);
\draw[guide,lightdash] (22,139)--(232,139) (22,109)--(78,109);
\draw[lightdash,cblue] (78,79)--(78,143) (146,79)--(146,143);
\draw[lightdash,crose] (180,79)--(180,126);
\draw[axis,->] (22,76)--(22,146);
\draw[axis,->] (18,79)--(235,79);
\node[anchor=east] at (16,109) {$j$};
\node[anchor=east] at (16,139) {$2k$};
\node at (241,79) {$\xi$};
\draw[carbon,line width=1pt] (22,79)--(40,79)--(40,92)--(78,92)--(78,109)--(180,109)--(180,125)--(207,125)--(207,139)--(231,139);
\draw[cblue,line width=1.8pt] (78,109)--(146,109);
\foreach \x in {78,146}{\filldraw[fill=cblue,draw=black,line width=.55pt] (\x,109) circle (2.35pt);}
\filldraw[fill=crose,draw=black,line width=.55pt] (180,125) circle (2.35pt);
\draw[trace,cblue] (83,119)--(141,119);
\node[text=black] at (112,129) {Same span};
\node[text=black] at (78,69) {$\theta_j$};
\node[text=black] at (146,69) {$s \theta_j$};
\node[text=black] at (180,69) {$\theta_{j+1}$};
\node[pnl] at (0,52) {(b)\quad Transfer for $\chi_U(Q,P)\ne 0$};
\foreach \y/\name/\clr in {30/Weight/cblue,8/Occupation/cgreen}{
 \node[anchor=west] at (12,\y) {\name};
 \node[font=\bepmath] at (78,\y) {$P$};
 \node[font=\bepmath] at (145,\y) {$Q$};
}
\draw[trace,black] (88,30)--(135,30);
\draw[trace,black] (135,8)--(88,8);
\node[text=black,fill=white,inner xsep=3pt] at (111,30) {$\bar U$};
\node[text=black,fill=white,inner xsep=3pt] at (111,8) {$\bar U^\dagger$};
\node[anchor=east,text=black] at (239,30) {$w(Q)\le s\,w(P)$};
\node[anchor=east,text=black] at (239,8) {$a(P)\le s\,a(Q)$};
\end{scope}
\node[pnl] at (0,78) {(c)\quad Pauli transfer matrix of any word};
\node[hint,text=black] at (69,60) {$P\in W^{\oplus m}$};
\node[hint,text=black] at (111,60) {$P\notin W^{\oplus m}$};
\node[hint,text=black,anchor=east] at (46,41) {$Q\in W^{\oplus m}$};
\node[hint,text=black,anchor=east] at (46,19) {$Q\notin W^{\oplus m}$};
\fill[sky!26] (50,32) rectangle (88,50);
\fill[deepblue!85] (88,6) rectangle (134,32);
\draw[black] (50,6) rectangle (134,50) (50,32)--(134,32) (88,6)--(88,50);
\node at (69,19) {$0$};
\node at (111,41) {$0$};
\draw[pointer,black] (194,36.7)--(194,31.7);
\node[text=black] at (194,43) {$\theta_{j+1}>s\,\theta_j$};
\node[font=\bepmath,text=black] at (194,25) {$\bar U\cA_W\bar U^\dagger=\cA_W$};
\node[hint,text=black] at (194,9) {Invariant algebra};
\end{tikzpicture}}
\caption{\label{fig:gap}\textbf{A rank gap obstructs universality.}
(a) If $\theta_{j+1}>s\theta_j$ for some $j<2k$, the span
$W_\kappa(\xi)$ is the same subspace $W$ for all
$\theta_j\le\xi\le s\theta_j$ (shaded). (b) When $\chi_U(Q,P)\ne0$,
weight is bounded along $\bar U$ and occupation along $\bar U^\dagger$.
Both bounds use the forward spread $s$. (c) With input labels $P$ and
output labels $Q$ ordered by membership in $W^{\oplus m}$, the Pauli
transfer matrix of every word is block diagonal, so $\cA_W$ is
invariant, which contradicts density.}
\end{figure}
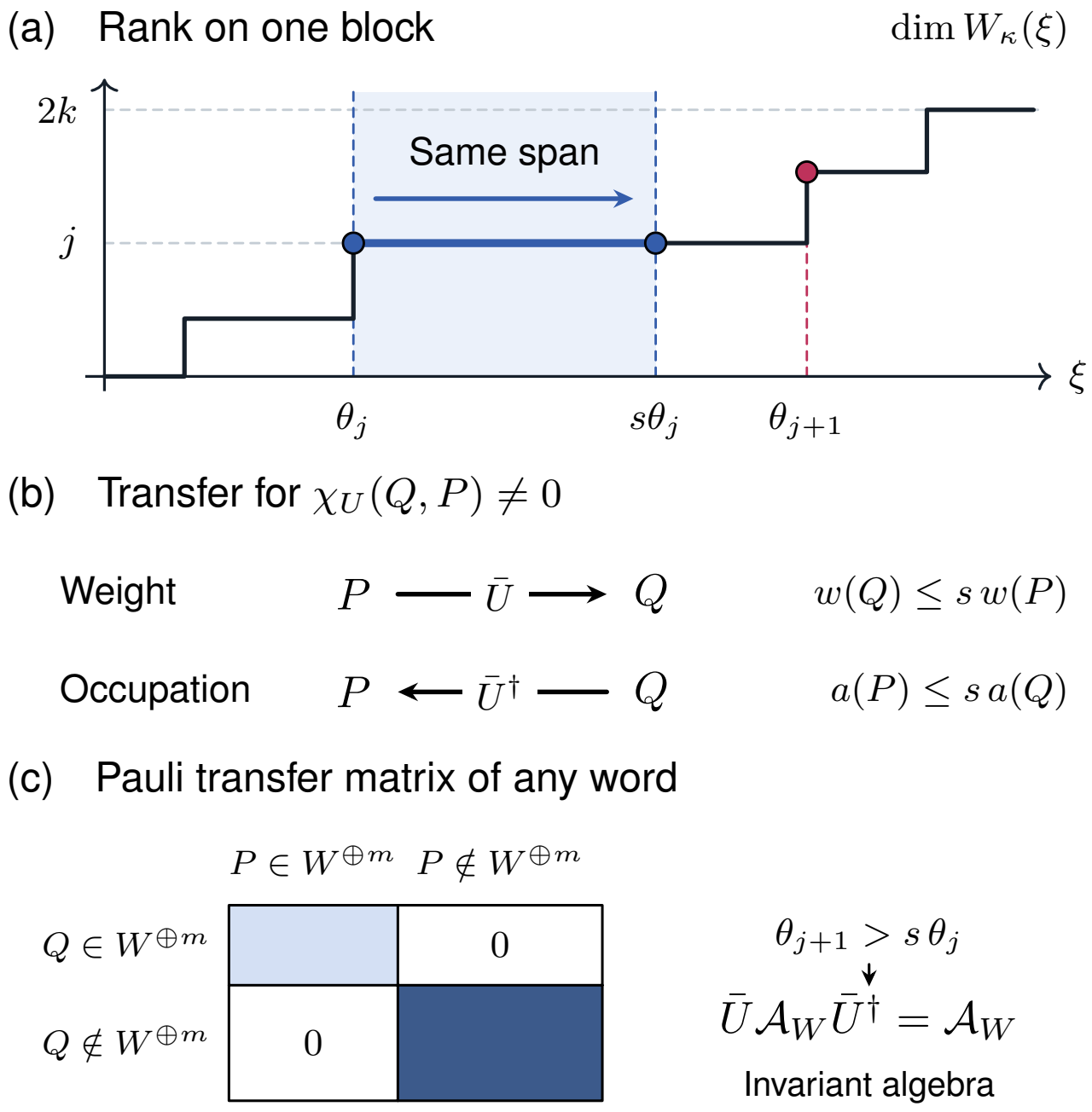

Suppose that $W=W_\kappa(\xi)=W_\kappa(s\xi)$ is a nonzero proper
subspace of $\cP$, and form on the full $m$ block logical register the
unital matrix algebra
\begin{equation}
 \cA_W=\Span_{\mathbb C}\{P:P\in W^{\oplus m}\},
 \label{eq:algebra}
\end{equation}
which is closed under multiplication because Pauli products add labels
modulo phase, and is generated by inserting single block Paulis of
cost at most $\xi$ into individual blocks.

For $\kappa=w$, conjugating any such generator by $\bar U$ produces a
linear combination of Paulis whose total weight is at most $s\xi$ by
Eq.~\eqref{eq:transport}, so every block component lies in
$W_w(s\xi)=W$. For $\kappa=a$, conjugating instead by $\bar U^\dagger$
bounds the maximum component occupation by $s\xi$, yielding the same
conclusion. In either case $\bar U$ (or $\bar U^\dagger$) maps
$\cA_W$ into itself, and because conjugation is invertible on a
finite dimensional algebra, this inclusion is an equality. Every word
and its closure must preserve $\cA_W$, as well as its
Hilbert--Schmidt orthogonal complement [Fig.~\ref{fig:gap}(c)].

Since $W$ is nonzero and proper, there exist a nonidentity Pauli
inside $\cA_W$ and another outside it. Both have equal
multiplicities of eigenvalues $+1$ and $-1$ and are therefore
unitarily conjugate, contradicting density. Setting $\xi=\theta_j(\kappa)$ rules out the gap of
Fig.~\ref{fig:gap}(a) and yields
\begin{equation}
 \theta_{j+1}(\kappa)\le s\,\theta_j(\kappa),\qquad 1\le j<2k ,
 \label{eq:gap}
\end{equation}
with the algebra construction keeping the rank at $2k$ regardless of
$m$.

Selecting a binary basis of $\cP$ greedily in order of increasing
$\kappa$ produces basis elements of costs $\theta_1(\kappa),\ldots,
\theta_{2k}(\kappa)$. Because both $w$ and $a$ are subadditive under
label addition (Appendix~\ref{app:paulis}), every nonidentity class
has cost at most
$\sum_{j=1}^{2k}\theta_j(\kappa)\le\theta_1(\kappa)\sum_{j=0}^{2k-1}s^j$.
Identifying the smallest and largest nonzero costs as $d,w_{\max}$ for
weight and $1/\dmax,1/\dmin$ for occupation proves
Eq.~\eqref{eq:ratios}.

\subsection{A commutator between two bases}\label{sec:commutator}

Because the gap argument treats weight and occupation separately, it
bounds only ratios of costs. To bound the disjointness itself, we pair
the two cost sequences in a group commutator whose support remains
small whenever one operator has low weight and the other has low
occupation.

Let $P$ and $Q$ be arbitrary logical Paulis on the $m$ block register,
allowing $P$ to span multiple blocks. Choosing a minimum weight
representative $P'$ and sampling $Q'$ from a distribution attaining
$a(Q)$, we factor $\tilde P=UP'U^\dagger=\prod_{i\in\supp(P')} \tilde P_i$,
where $\tilde P_i$ is the conjugate of the single wire factor at $i$,
and all $\tilde P_i$ commute even when their supports overlap. In the
group commutator
\begin{equation}
 \Gamma=\tilde PQ'\tilde P^\dagger (Q')^\dagger,
\end{equation}
every $\tilde P_i$ whose forward cone $\cK_i$ misses $Q'$ cancels its
inverse, and because $Q'$ is a tensor product, its factors outside the
remaining cones cancel as well. Summing over occupied inputs gives a
single step version of the commutator estimate of
Refs.~\cite{JochymKubicaYoder2018,Webster2022},
\begin{align}
 \mathbb E|\supp \Gamma|
 &\le \sum_{i\in\supp(P')}|\cK_i|
        \sum_{y\in \cK_i}\Pr[y\in\supp(Q')]\nonumber\\
 &\le s^2 w(P)a(Q).
 \label{eq:comm}
\end{align}

Whenever the right-hand side of Eq.~\eqref{eq:comm} is strictly below
$d$, some realization of $Q'$ yields a commutator of support smaller
than the product distance $d$. Error detection then forces its
compression to the codespace to be scalar, and because $\Gamma$
preserves the code, that scalar is a phase independent of the chosen
representatives. If this holds against every $Q$ in a binary Pauli
basis on each block, then $\bar U P\bar U^\dagger$ is a simultaneous
eigenoperator under conjugation by that basis and must therefore be a
single Pauli up to phase, since the joint eigenspaces are the
one dimensional Pauli lines (Appendix~\ref{app:paulis}).

Specializing $P$ to the single block weight basis and $Q$ to the
single block occupation basis, each inserted into every block, we see
that if $s^2\theta_{2k}(w)\theta_{2k}(a)<d$, every generator maps all
Pauli generators to Paulis and thus acts as a logical Clifford. Since
the projective Clifford group on a finite register is finite, density
requires
\begin{equation}
 d\le s^2 \theta_{2k}(w)\theta_{2k}(a).
 \label{eq:cross}
\end{equation}
By Eq.~\eqref{eq:gap}, $\theta_{2k}(w)\le s^{2k-1}d$, while the
occupation factor obeys both $\theta_{2k}(a)\le 1/\dmin$ and
$\theta_{2k}(a)\le s^{2k-1}/\dmax$, i.e.,
\begin{equation}
 \theta_{2k}(a)\le\min\{1/\dmin,\ s^{2k-1}/\dmax\}.
\end{equation}
Substituting these estimates into Eq.~\eqref{eq:cross} proves both
inequalities in Eq.~\eqref{eq:width}.\done

At wire spread $s=1$ (single qubit gates and wire permutations),
cleaning any single site shows that every nonidentity class in a code
with $d>1$ can avoid any chosen wire. Averaging uniformly over the
avoided wire gives $a(P)\le 1-1/N$, hence $\dmin>1$, which already
contradicts Eq.~\eqref{eq:width}. More generally, multiblock
transversal gates such as a transversal CNOT across two blocks have
wire spread $s=2$ but preserve a fixed coarse-grained partition
$\mathcal B$ whose parts are error detecting (for $\cC^{\otimes m}$,
grouping the $m$ counterpart wires at each coordinate into one part
gives $N$ parts with part distance $d_{\mathcal B}=d>1$). Replacing
physical wires by the parts of any fixed partition $\mathcal B$
throughout the proof of Theorem~\ref{thm:width} yields
$\delta_{\min,\mathcal B}\le s_{\mathcal B}^{2\tilde k+1}$ for the
resulting code of total logical width $\tilde k=mk$ and part spread
$s_{\mathcal B}$. Whenever $d_{\mathcal B}>1$, averaging uniformly
over the avoided part gives
$\delta_{\min,\mathcal B}\ge|\mathcal B|/(|\mathcal B|-1)>1$, so
$s_{\mathcal B}=1$ is excluded independently of $m$, recovering the
full stabilizer Eastin--Knill theorem. For fixed wire spread $s>1$,
the two exponents in Eq.~\eqref{eq:width} separate a packing bound
shared by all classes from one attained by even a single class.

\subsection{A lower bound on the number of calls}\label{sec:short}

While the width bound constrains groups generated by words of
arbitrary length, we now turn to the second resource: the number of
calls needed in a word.

When the disjointness is large, an individual generator of bounded
spread must map every minimum weight logical Pauli to another
Pauli~\cite{Webster2022}. Nothing forces the image to remain of
minimum weight, however, and a sequence of calls can exploit this
freedom. In the path of Sec.~\ref{sec:axes}, with $L$ slots at
concatenation level $r$, the logical $Z_j$ in slot $j$ has minimum
weight $d=3^r$, and the shift $\bar S$ followed by the $\pi/4$ phase
gate $T_0$ acts as
\begin{equation}
 Z_j\ \xrightarrow{\ \bar S^{L-j}\ }\ X_0\
       \xrightarrow{\ T_0\ }\ \frac{X_0+Y_0}{\sqrt{2}} .
 \label{eq:escape}
\end{equation}
After $L-j$ shifts the qubit has wrapped around once, transforming
$Z_j$ into $X_0$ of minimum weight $7^{r+1}$, which the phase gate
then maps out of the Pauli group. Section~\ref{sec:discussion}
examines the implications for the no-go theorem of
Ref.~\cite{Webster2022}.

This mechanism immediately raises a quantitative question: how many
calls must pass before a minimum weight Pauli can leave the Pauli
group? Tracking the weight step by step through successive
commutators gives a compilation lower bound even when the logical
width is large enough to permit density.

Fix a logical Pauli frame so that the single qubit axes correspond to
logical Pauli classes. For $0<\epsilon<1/(2\sqrt{2})$, let
$\tau_\epsilon$ denote the maximum, over all $2mk$ addressed
single qubit targets $T_j$ and $H_jT_jH_j$ acting trivially on the
remaining wires, of the minimum number of physical calls (each of
forward spread at most $s$, including any inverses) needed to
approximate the target to diamond error at most $\epsilon$ on the full
register, with $\tau_\epsilon=\infty$ if a target is unreachable.

\begin{corollary}[Call count]\label{cor:time}
Without assuming density, let $s>1$ bound the forward spread of each
call preserving the product code. If $s^{\tau+1}<\dmin$, every word
of length $\tau$ maps each logical Pauli of weight $d$ to a Pauli
under conjugation, and consequently
\begin{equation}
 \tau_\epsilon\ge \log_s\dmin-1 .
 \label{eq:time}
\end{equation}
\end{corollary}

\emph{Proof of Corollary~\ref{cor:time}.}---Let $P_0$ be a logical
Pauli of weight $d$, and let $P_\nu$ denote its image after $\nu$
calls. Suppose inductively that $P_{\nu-1}$ is a Pauli of weight at
most $s^{\nu-1}d$. Against any member $Q$ of a logical Pauli basis,
Eq.~\eqref{eq:product} gives $a(Q)\le1/\dmin$, so the right-hand side
of Eq.~\eqref{eq:comm} for the $\nu$th call satisfies
\begin{equation}
 s^2 w(P_{\nu-1})a(Q)
 \le \frac{s^{\nu+1}d}{\dmin}<d,
 \qquad 1\le\nu\le \tau .
 \label{eq:prefix}
\end{equation}
Hence $P_\nu$ is again a Pauli up to sign, and Eq.~\eqref{eq:transport}
bounds its weight by $w(P_\nu)\le s^\nu d$, closing the induction.
(Iterating step by step avoids the steeper $s^{2\tau}$ factor that
applying the commutator bound to the entire word at once would incur.)

Now pick a logical wire $j$ on which $P_0$ acts nontrivially, so that
at least one of $Z_j,X_j$ anticommutes with $P_0$, and choose that
axis $\sigma$ together with the corresponding target $T_j$ or
$H_jT_jH_j$. Up to global phase this target equals
$e^{-i\pi \sigma/8}$, whose conjugation sends
\begin{equation}
 P_0\ \longmapsto\ \frac{P_0-i\sigma P_0}{\sqrt{2}} .
 \label{eq:split}
\end{equation}
Because $P_0$ and $-i\sigma P_0$ are orthogonal Hermitian Paulis, the
Pauli image of $P_0$ under any short word has zero overlap with at
least one of them. Testing the channel difference on $P_0/2^{mk}$
against that missing Pauli yields a diamond distance of at least
$1/(2\sqrt{2})$ by the same trace norm test as in Eq.~\eqref{eq:h-test}.
Approximating this target within $\epsilon<1/(2\sqrt{2})$ therefore
requires $s^{\tau+1}\ge\dmin$, proving Eq.~\eqref{eq:time}.\done

Although an individual phase gate such as $T_0$ can take a single
call, the bound constrains the worst case cost across \emph{both} axes
on \emph{every} logical qubit. For a dense generating set,
Theorem~\ref{thm:width} and Corollary~\ref{cor:time} combine into the
simultaneous resource bound
\begin{equation}
 \log_s\dmin\le\min\{2k+1,\,\tau_\epsilon+1\}.
 \label{eq:resources-both}
\end{equation}

\section{Matching both bounds on the cyclic family}\label{sec:matching}

Section~\ref{sec:converse} bounds the logical width and call count in
terms of disjointness without evaluating that invariant for a specific
code. We now compute the disjointness of the cyclic register directly.
Doing so shows both that the cyclic family attains the logarithmic
scalings of Sec.~\ref{sec:converse} up to constant factors, and that
its growing logical width is intrinsic to the code, even if most of the
logical qubits are frozen in an attempt to find new gates on those
that remain.

\begin{result}[Cyclic packing]\label{thm:packing}
For the code of Theorem~\ref{thm:cyclic},
\begin{equation}
 (15/7)^r\le\Delta\le\dmin\le(15/7)^{r+1}.
 \label{eq:cyclicpack}
\end{equation}
Take any number of copies and impose any consistent set of commuting
logical Pauli constraints, possibly across copies. If $k'\ge1$ free
logical qubits remain and the resulting code admits dense generators
of forward spread at most $s>1$, then
\begin{equation}
 k'\ge\frac{r\log_s(15/7)-1}{2}.
 \label{eq:frozen}
\end{equation}
This remains necessary for joint gates on any number of identical
copies of the resulting code, with $k'$ counted per such code.
\end{result}

Section~\ref{sec:kernels} proves Eq.~\eqref{eq:cyclicpack} through an
explicit packing, and Sec.~\ref{sec:freezing} deduces
Eq.~\eqref{eq:frozen} from it. Section~\ref{sec:axes} then evaluates
the costs of individual logical operators and establishes the matching
orders.

\subsection{One choice per concatenation level}\label{sec:kernels}

\emph{Proof of Theorem~\ref{thm:packing}.}---To bound the disjointness
from below, we need many representatives of each logical Pauli with
small overlap. Concatenation supplies them naturally: the 15 qubit
seed code offers multiple choices of support, and making an
independent choice at each level multiplies the number of
representatives.

We label the 15 seed wires by the nonzero vectors of $\FF^4$. For each
of the 15 nonzero binary linear forms $\phi$, the seven nonzero points
in $\ker\phi$ form a valid support for logical $X$ (their indicator is
the complement of the evaluation of $\phi$), for logical $Z$ (their
number is odd and their labels sum to zero), and hence for logical $Y$
as well (Appendix~\ref{app:encoding}). Since the forms vanishing at
any fixed point constitute a three dimensional dual subspace, each
wire lies in exactly seven of these 15 kernels.

Given any nonidentity logical Pauli of the cyclic register, we first
choose an outer representative on the 15 intact inner blocks in every
ordinary slot. At a rotation boundary, we clean the one or two Steane
positions in $\mathcal E_j$ and apply the completed frame changes on
the remaining positions, obtaining a representative supported
exclusively on intact $B_r$ blocks even where a rotating block has
been decoded down to an unprotected physical wire.

We next select a sequence of $r$ nonzero linear forms, one per
concatenation level, and use the same form at every active node of its
level across the register: each active node carrying $X$, $Y$, or $Z$
passes that Pauli to the seven children in the kernel and identity to
the others, while inactive nodes pass identity everywhere. At the
first level where two sequences differ, at least one active node
selects distinct child sets whose descendants remain active all the
way to the leaves, ensuring that the resulting physical
representatives have distinct supports. Because the path from the root
to any given leaf allows at most seven choices per level for that leaf
to be occupied, we obtain
\begin{equation}
 M_{7^r}(P)\ge15^r\quad\text{for every }P\ne0 .
 \label{eq:kernel}
\end{equation}
In the opposite direction, every representative of $X_0$ occupies at
least $7^{r+1}$ of the $15^{r+1}$ wires \emph{inside slot zero}, so
averaging the wire occupations within that slot yields
$a(X_0)\ge(7/15)^{r+1}$. Combining Eqs.~\eqref{eq:distinct} and
\eqref{eq:kernel} establishes Eq.~\eqref{eq:cyclicpack}.

\subsection{Freezing cannot remove the width cost}\label{sec:freezing}

This packing also shows that fixing most of the logical qubits cannot
eliminate the width requirement. Freezing logical qubits enlarges the
stabilizer, and enlarging the stabilizer never decreases the minimum
disjointness.

Let $\cS\subseteq\cS'$ denote the binary stabilizer spaces before and
after imposing the commuting logical constraints, so that their
symplectic orthogonals satisfy
\begin{equation}
 (\cS')^\perp\setminus\cS'\ \subseteq\
 \cS^\perp\setminus\cS .
 \label{eq:child}
\end{equation}
For any representative on the left, adding elements of $\cS$ leaves
its child logical class intact because every parent stabilizer remains
a stabilizer of the child code. Every nonidentity child class
therefore contains all representatives of at least one nonidentity
parent class and can inherit that parent class's optimal distribution
unchanged, giving $\dmin(\mathrm{child})\ge\dmin(\mathrm{parent})$.
Since taking identical copies leaves $\dmin$ unchanged by
Eq.~\eqref{eq:product}, applying Theorem~\ref{thm:width} to the child
code yields $(15/7)^r\le s^{2k'+1}$ for any dense generating set of
bounded spread on the child, whether or not it derives from the parent
generators.\done

\subsection{Where the asymmetry enters}\label{sec:axes}

While the bounds above rely only on the least disjoint logical
operator, the lower bound on an addressed Hadamard in
Sec.~\ref{sec:addressed} exploits the asymmetry between the logical
$X$ and $Z$ axes. We now quantify that asymmetry and compare the
cyclic register with the general bounds of Sec.~\ref{sec:converse}.

The slot zero disjointness values can be evaluated exactly. Applying
the kernel construction across all $r+1$ levels attains the upper
bound for $X_0$. For $Z_0$, we instead use the 35 triples
$\{u,v,u+v\}$ of distinct nonzero labels: each unordered pair
determines a unique triple containing three pairs, so every label lies
in seven triples. Repeating a shared choice of triple at each level
and matching against the weight lower bound inside slot zero gives
\begin{equation}
 \delta(X_0)=(15/7)^{r+1},\qquad
 \delta(Z_0)=5^{r+1}.
 \label{eq:twoaxes}
\end{equation}
Both ratios in Eq.~\eqref{eq:ratios} are therefore at least
$(7/3)^{r+1}$, so at $s=2$ each separately enforces
$k\ge\frac12\log_2[1+(7/3)^{r+1}]$. Here weight detects the cost of
sending $Z_0$ to $X_0$, while occupation detects the same cost in the
reverse direction via Eq.~\eqref{eq:transport}.

The path in Eq.~\eqref{eq:escape} realizes these comparisons at a
single boundary. Factoring the outer change of basis through an
intermediate stage in which the four summation directions and the data
direction are five separate coordinate vectors
(Appendix~\ref{app:encoding}) adds only a constant number of layers.
In the corresponding slot $j$, a single inner block $B_r$ holds the
logical qubit while the other blocks occupy fixed states, giving
$w(Z_j)=3^r$, $w(X_j)=7^r$, and, by averaging over that one data
block, $\delta(X_j)\le(15/7)^r$. Combining these values with the lower
bounds of Theorems~\ref{thm:cyclic} and \ref{thm:packing} yields
\begin{equation}
 \Delta=\dmin=(15/7)^r,\qquad
 d_{\mathrm{part}}(\cC,\mathcal B)=d=3^r
 \label{eq:coordinate}
\end{equation}
for every one of the five native partitions. In particular, this
boundary supplies the minimum weight input of Eq.~\eqref{eq:escape}:
shifting it from slot $j$ to slot zero executes one wraparound and
exchanges its logical $Z$ and $X$ axes by Eq.~\eqref{eq:logicalshift}.
At $r=1$, the supports in Fig.~\ref{fig:spread}(b) correspond to one
triple inside a single block for $Z_j$ and a seven point kernel at
both levels for $X_0$.

For any of our paths, Eq.~\eqref{eq:cyclicpack} gives
$\log\dmin=\Theta(r)$, while both generating sets have spread at most
two, logical width $L=\Theta(r)$, and exact implementations of every
$T_j$ and $H_jT_jH_j$ in $O(L)$ calls. Equation~\eqref{eq:resources-both}
therefore establishes the matching scalings
\begin{equation}
 k=\Theta(\log\dmin),\qquad
 \tau_\epsilon=\Theta(\log\dmin).
 \label{eq:matched}
\end{equation}
Because imposing commuting stabilizer constraints cannot lower $\dmin$,
both lower bounds also persist after freezing logical qubits and scale
as $\Omega(\log d_{\mathrm{parent}})$ in the original parent distance
at any fixed $s>1$ by Eq.~\eqref{eq:parameters}. To obtain a general
statement in terms of the code distance itself, we next introduce a
spatial locality assumption on the checks.

\section{Local checks force large packings}\label{sec:geometry}

The bounds of Sec.~\ref{sec:converse} are expressed in terms of
disjointness, which is difficult to compute in
general~\cite{BostanciKubica2021}. For codes with geometrically local
checks, however, we can bound the disjointness from below directly in
terms of the code distance, so that the same resource limits apply
without any knowledge of the logical operators.

Whereas the cyclic register derives its packing from concatenation,
geometrically local codes admit a distinct mechanism: logical support
can be cleaned out of many separated regions without translating a
logical operator or moving an excitation. This distinction is
particularly important for fracton
models~\cite{Haah2011,VijayHaahFu2016}, where individual excitations
have restricted mobility. Our gate model drops the
circuit locality assumption of Bravyi and
K\"onig~\cite{BravyiKonig2013}: physical gates may couple arbitrarily
distant qubits, as in architectures with coherent qubit shuttling or
nonlocal interconnects~\cite{Bluvstein2024}, provided each step keeps
error spread bounded. Theorem~\ref{thm:geometric} and
Corollary~\ref{cor:geometry} show that the static spatial locality of
the checks in $D\ge2$ dimensions alone forces
$\Delta=\Omega(d^{1/(D-1)})$, without assuming excitation
mobility, and therefore still imposes logarithmic width and
call count overhead. This packing bound complements constraints from
circuit locality~\cite{BravyiKonig2013}, earlier disjointness analyses
for topological codes~\cite{JochymKubicaYoder2018,Webster2022,PhysicsCommons6853},
and bounds based on the
intrinsic metric of the check graph~\cite{LuDing2026}.

\begin{result}[Spatial packing]\label{thm:geometric}
Fix $D\ge2$. Place at most $\rho$ qubits per unit cell in a
cubic lattice in $D$ dimensions of side length $\Lambda$, with open or
periodic boundaries. Suppose the stabilizer has a generating set of
diameter at most $R$, for an integer $R\ge1$, in the coordinate
supremum metric, using cyclic distance on periodic axes. There is a
constant
$C>0$, depending only on $D,\rho,R$, such that every such code with
$k\ge1$ satisfies
\begin{equation}
 \min_{P\ne0}\frac{M_D(P)}{D}\ \ge\
 C d^{1/(D-1)} .
 \label{eq:gridpack}
\end{equation}
In particular both $\Delta$ and $\dmin$ obey this lower bound,
uniformly in the system size $\Lambda$ and in the number of logical
qubits.
\end{result}

\begin{corollary}[Local checks]\label{cor:geometry}
Take any number of identical blocks of a code in
Theorem~\ref{thm:geometric}. For calls preserving the code with forward
spread at most $s$, with $s>1$ fixed and $0<\epsilon<1/(2\sqrt{2})$,
\begin{equation}
 \tau_\epsilon\ge\frac{\log_s d}{D-1}-O(1).
 \label{eq:geotime}
\end{equation}
If the generated group is dense, one also has
\begin{equation}
 k\ge\frac{\log_s d}{2(D-1)}-O(1).
 \label{eq:geowidth}
\end{equation}
Here each $O(1)$ term depends only on $s,D,\rho,R$. The gates may
connect arbitrarily distant physical wires.
\end{corollary}

\emph{Proof of Theorem~\ref{thm:geometric}.}---The proof proceeds in
two steps. Section~\ref{sec:box} shows that any box whose boundary
surface is small compared with $d$ can be cleared of logical support,
regardless of its volume. Section~\ref{sec:offset} uses this
surface limited cleaning to push every logical operator onto a grid of
walls and then shifts the grid to build a large packing with bounded
overlap.

\subsection{Cleaning a box at the cost of its boundary}\label{sec:box}

We first determine which spatial regions can be freed of logical
support. A region is \emph{cleanable} if no nontrivial logical Pauli
can be supported entirely inside it. Two standard consequences of the
cleaning lemma and check locality~\cite{BravyiTerhal2009,HaahPreskill2012}
are needed (proved in Appendix~\ref{app:cleaning}): first, logical
support can be removed from a cleanable region by multiplying only
stabilizer generators that intersect that region, and second, any union of
cleanable regions separated by pairwise distances greater than $R$ is
itself cleanable.

Consider a coordinate box with side lengths at most $\lambda$ (also
satisfying $\lambda+2R<\Lambda/2$ along periodic axes). A sufficient
condition for the box to be cleanable is
\begin{equation}
 6D\rho R(\lambda+2R)^{D-1}<d .
 \label{eq:box}
\end{equation}
The surface exponent $D-1$ arises because only two thin boundary
shells need to remain smaller than $d$. Given any centralizing Pauli
supported inside the box, cleaning its inner boundary layer of
thickness $2R$ creates extra support at distance at most $R$ outside
the box. Because the remaining deep interior and this exterior shell
are separated by more than $R$, they commute with every stabilizer
generator independently. The exterior shell contains fewer than $d$
qubits and is therefore a stabilizer, so stripping it off leaves an
equivalent representative inside a strictly smaller box. Iterating
this reduction proves Eq.~\eqref{eq:box} even when the box volume
greatly exceeds $d$.

\subsection{A common offset in every direction}\label{sec:offset}

Cleaning one collection of boxes pushes a logical operator onto the
walls between them, and shifting the walls across multiple offsets yields
a packing in which no qubit is covered too often.

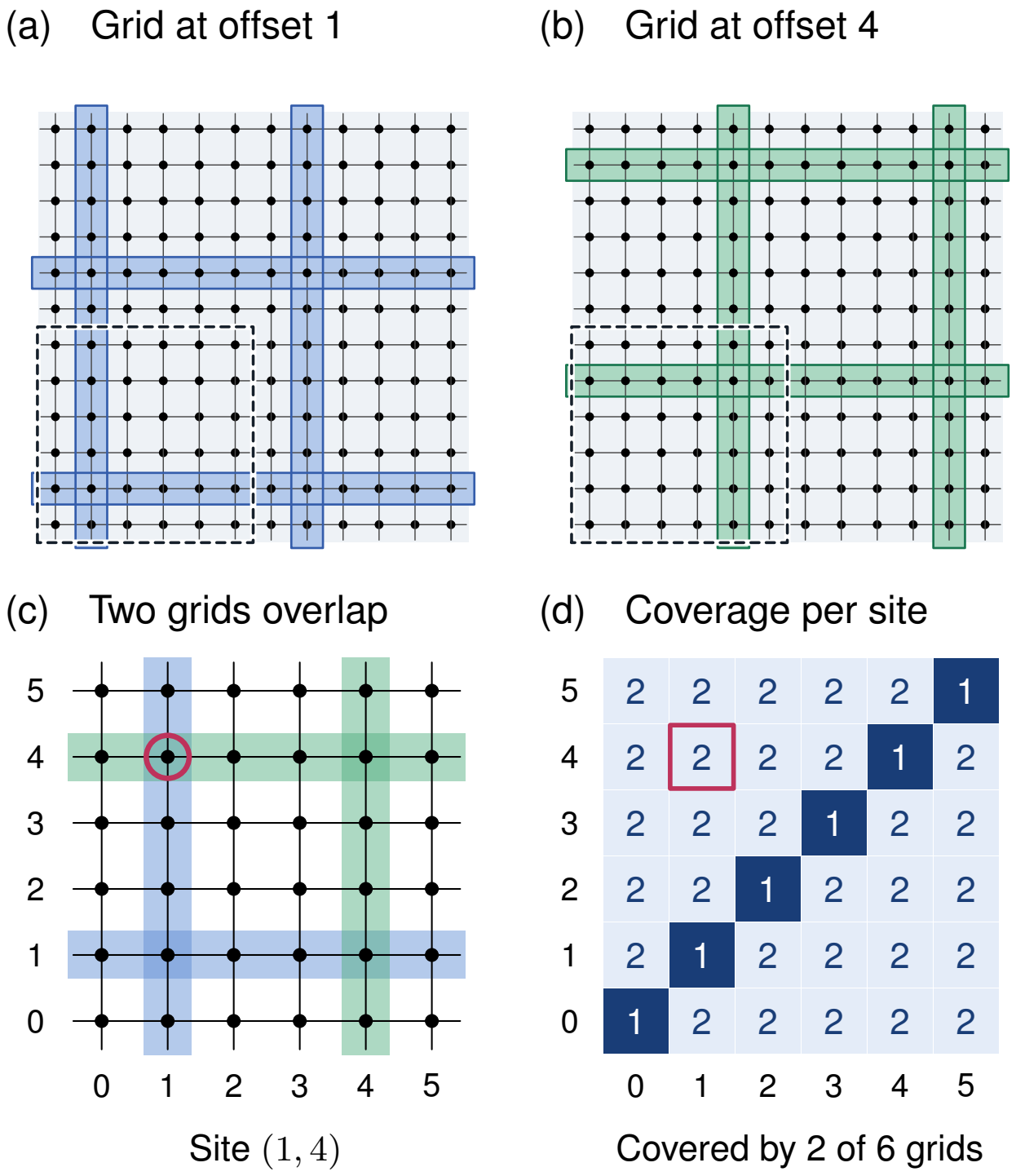
\begin{figure}[tbp]
\centering
\resizebox{.975\columnwidth}{!}{\begin{tikzpicture}[bep]
\path[use as bounding box] (0,0) rectangle (244,278);
\node[pnl] at (0,272) {(a)\quad Grid at offset 1};
\node[pnl] at (127,272) {(b)\quad Grid at offset 4};
\foreach \origin/\j/\clr/\tint in {12/1/cblue/sky,139/4/cgreen/leaf}{
 \begin{scope}[shift={(\origin,154)},x=8.55pt,y=8.55pt]
  \fill[frost] (-.48,-.48) rectangle (11.48,11.48);
  \foreach \v in {0,6}{
   \fill[\tint!46] (\v+\j-.44,-.65) rectangle (\v+\j+.44,11.65);
   \fill[\tint!46] (-.65,\v+\j-.44) rectangle (11.65,\v+\j+.44);
  }
  \foreach \v in {0,...,11}{
   \draw[black!72,line width=.28pt] (\v,-.43)--(\v,11.43) (-.43,\v)--(11.43,\v);
   \foreach \m in {0,...,11}{\fill[black] (\m,\v) circle (1.05pt);}
  }
  \foreach \v in {0,6}{
    \draw[\clr,line width=.52pt] (\v+\j-.44,-.65) rectangle (\v+\j+.44,11.65);
    \draw[\clr,line width=.52pt] (-.65,\v+\j-.44) rectangle (11.65,\v+\j+.44);
  }
  \draw[white,line width=1.5pt] (-.5,-.5) rectangle (5.5,5.5);
  \draw[lightdash,carbon,line width=.69pt] (-.5,-.5) rectangle (5.5,5.5);
 \end{scope}
}
\node[pnl] at (0,133) {(c)\quad Two grids overlap};
\node[pnl] at (127,133) {(d)\quad Coverage per site};
\foreach \origin in {23,150}{
 \begin{scope}[shift={(\origin,36)},x=15.7pt,y=15.7pt]
 \foreach \i in {0,...,5}{
   \node[font=\bepsmall] at (\i,-.98) {\i};
   \node[font=\bepsmall] at (-1,\i) {\i};
 }
 \ifnum\origin=23
  \foreach \i/\clr in {1/sky,4/leaf}{
    \fill[\clr,opacity=.45] (\i-.36,-.51) rectangle (\i+.36,5.51);
    \fill[\clr,opacity=.45] (-.51,\i-.36) rectangle (5.51,\i+.36);
  }
  \foreach \i in {0,...,5}{
    \draw[black,line width=.4pt] (\i,-.43)--(\i,5.43) (-.43,\i)--(5.43,\i);
    \foreach \j in {0,...,5}{\fill[black] (\i,\j) circle(1.65pt);}
  }
  \draw[crose,line width=1.28pt] (1,4) circle (5.1pt);
 \else
  \foreach \i in {0,...,5}{\foreach \j in {0,...,5}{
   \ifnum\i=\j
     \fill[deepblue] (\i-.49,\j-.49) rectangle (\i+.49,\j+.49);
     \node[white] at (\i,\j) {1};
   \else
     \fill[sky!16] (\i-.49,\j-.49) rectangle (\i+.49,\j+.49);
     \node[deepblue] at (\i,\j) {2};
   \fi
  }}
  \draw[crose,line width=1.1pt] (.52,3.52) rectangle (1.48,4.48);
 \fi
 \end{scope}
}
\node at (62,5) {Site $(1,4)$};
\node at (189,5) {Covered by 2 of 6 grids};
\end{tikzpicture}}
\caption{\label{fig:walls}\textbf{Packing by shifting a grid.}
(a,b) Wall sets $\mathcal W_1$ (blue) and $\mathcal W_4$ (green) for
$R=1$ and $n_{\mathrm{w}}=6$: in every six cell interval along each
axis, the layer at offset 1 or 4 is marked. Dots are cells, and the
dashed square is the tile enlarged in (c). Cleaning the boxes between
the walls leaves a representative supported on the walls. (c) Site
$(1,4)$ lies in both grids. (d) Number of the six grids that cover each
site of the tile: one where both coordinates have the same offset, two
elsewhere. In $D$ dimensions a site lies in at most $D$ grids, which
caps how many of the $n_{\mathrm{w}}$ representatives can use it.}
\end{figure}

Choose a positive integer $\nw$ of order $d^{1/(D-1)}$ small enough
that boxes of side at most $2\nw R$ satisfy the cleaning conditions
above, a choice justified uniformly in the system size (including
periodic boundaries) in Appendix~\ref{app:cleaning}. Along each
coordinate axis, we partition the cells into intervals of lengths
between $\nw R$ and $2\nw R$ and mark, inside \emph{every} interval,
the $R$ layers starting at the zero based offset $jR$. Using the same index $j$ along all $D$ axes, we take the union of the
marked layers over the axes as the wall set $\cW_j$ for $0\le j<\nw$
[Figs.~\ref{fig:walls}(a) and \ref{fig:walls}(b)].

The complement of $\cW_j$ consists of boxes of side at most $2\nw R$
separated by at least $R$ wall layers, so their pairwise distances
exceed $R$ and they can be cleaned simultaneously. For any fixed
nonidentity logical Pauli $P$, cleaning these boxes produces a
representative $P'_j$ supported on $\cW_j$. While the cleaning
stabilizers depend on $P$, the wall grids $\cW_j$ themselves depend
only on the lattice geometry and code parameters.

Because a qubit's first coordinate selects at most one offset $j$, its
second coordinate at most one more, and so on across all $D$ axes, the
shared offset limits the number of wall sets containing any given
qubit to at most $D$ [Figs.~\ref{fig:walls}(c) and \ref{fig:walls}(d)]. Drawing uniformly from
the $\nw$ representatives gives $\delta(P)\ge \nw/D$. To extract a
collection of \emph{distinct} representatives, observe that any
repeated representative has nonempty support, so any qubit in that
support bounds its multiplicity by $D$. Discarding duplicates leaves
\begin{equation}
 M_D(P)\ge\lceil \nw/D\rceil,\qquad
 \Delta\ge \nw/D^2 ,
 \label{eq:collisions}
\end{equation}
with the same cap $D$ across every logical class. Adjusting the
constant $C$ to cover bounded values of $d$ completes the proof of
Theorem~\ref{thm:geometric}.\done

\emph{Proof of Corollary~\ref{cor:geometry}.}---Substituting
$\dmin\ge C d^{1/(D-1)}$ into Eq.~\eqref{eq:time} and, under density,
into Eq.~\eqref{eq:width} yields Eqs.~\eqref{eq:geotime} and
\eqref{eq:geowidth}. For example, in two dimensions at $s=2$ we obtain
$\tau_\epsilon\ge\log_2 d-O(1)$ and $k\ge\tfrac12\log_2 d-O(1)$.
Because the construction relies solely on check locality and box
cleaning, it applies equally to codes without translation symmetry and
to fracton models with immobile excitations.\done

\section{What is universal across code sizes?}\label{sec:discussion}

Relaxing strict transversality on a fixed error detecting partition to
bounded physical wire spread $s>1$ replaces the Eastin--Knill
impossibility with a quantitative resource tradeoff:
universal gates exist at every code size, but both the logical width
and the worst case call count must grow with the disjointness. We now
examine what this separation of scales implies for intermediate
recovery, what it implies for the scope of an earlier no-go theorem,
and how the
cyclic family compares with finite codes designed for large partition
distance, before closing with open questions.

\subsection{Recovery between calls}

The cyclic register separates two time scales: the physical noise
bound holds for each single call at every code size, whereas universal
control of a specified logical qubit requires a growing number of
calls. This separation has an immediate physical consequence for
recovery between calls. Consider any exact physical implementation of
$H_0$ as a single uninterrupted unitary, and inject a fixed
minimum weight representative of $Z_0$ with probability $p^{3^{r+1}}$
(doing nothing otherwise). This input distribution is local stochastic
at rate $p$ by Eq.~\eqref{eq:ls}, yet by the coefficient test in
Eq.~\eqref{eq:h-test} the propagated error must occupy at least
$7^{r+1}$ wires. Testing its full support forces any valid output
local stochastic rate $f_r(p)$ to obey
\begin{equation}
 f_r(p)\ \ge\ p^{(3/7)^{r+1}} ,
 \label{eq:uninterrupted}
\end{equation}
which approaches one for every fixed $0<p<1$ as $r$ grows. Recovery
between calls therefore fundamentally changes what can be guaranteed
physically, even though it leaves the ideal logical unitary unchanged.

The same mechanism bounds from below the number of intermediate recovery
rounds required. Suppose $H_0$ is implemented (to diamond error below
$1/2$) by $\tau$ unitary segments
$U_1,\ldots,U_\tau$ preserving the codespace and separated by $\tau-1$
rounds of ideal recovery, and suppose each segment $U_\nu$ maps every
local stochastic input ensemble of rate $p$ to an output ensemble before
recovery of rate at most $q<1$ in the physical support model of
Sec.~\ref{sec:model}. By Eq.~\eqref{eq:cone-necessity}
(Appendix~\ref{app:paulis}), each segment's forward spread obeys
$s_\nu\le\log p/\log q$. Because ideal recovery acts as the identity on
the codespace, the overall logical action coincides with that of
$U_\tau\cdots U_1$, whose forward spread is at most
$\prod_{\nu=1}^\tau s_\nu$. The support argument of Eq.~\eqref{eq:h-test}
therefore requires
$(7/3)^{r+1}\le\prod_{\nu=1}^\tau s_\nu\le(\log p/\log q)^\tau$,
which rearranges to
\begin{equation}
 q\ \ge\ p^{(3/7)^{(r+1)/\tau}} ,
 \label{eq:recovery-rounds}
\end{equation}
generalizing Eq.~\eqref{eq:uninterrupted} ($\tau=1$). For any fixed
$0<p<q<1$, maintaining a uniform physical noise bound before recovery
across segments demands at least
\begin{equation}
 \tau\ \ge\ \frac{(r+1)\log(7/3)}{\log(\log p/\log q)}=\Omega(\log d)
 \label{eq:recovery-count}
\end{equation}
recovery intervals, matching the $\tau=O(\log d)$ calls (with
$q=\sqrt{2p}$) achieved by the cyclic register.

\subsection{Two forms of the disjointness obstruction}

Because our cyclic family is universal at every code size while its
disjointness diverges, it clarifies the scope of the no-go theorem of
Webster et al.~\cite{Webster2022}: the single generator restriction
established in their proof remains valid, whereas extending that
obstruction to arbitrarily long products requires additional control
over the logical operators, such as bounded logical width or fixed word
length.

Theorem 2 and Corollary 1 of the journal version of
Ref.~\cite{Webster2022} link divergent disjointness to the absence of
universal sets of bounded spread, local noise preserving unitaries.
Their Eqs.~(11) and (12) first maximize the packing within each Pauli
class and then minimize over classes, giving
$\min_{P\ne0}\sup_c M_c(P)/c$ (which lies between $\Delta$ and
$\dmin$) for distinct representatives and $\dmin$ when repetitions are
allowed. By Theorem~\ref{thm:packing}, the cyclic register diverges
under every one of these conventions.

The subtle quantifier lies in passing from a single generator to the
group it generates. The proof of Theorem 2 in Ref.~\cite{Webster2022}
shows that an individual generator of bounded spread maps every
minimum weight logical Pauli to another Pauli, matching our
Eq.~\eqref{eq:comm} whenever $\dmin>s^2$. Iterating this conclusion
across a sequence of calls, however, requires controlling the weight
of the image: even with the identity included, weight $d$ classes need
not form a subgroup. In two identical blocks, for instance, a product
of minimum weight operators on separate blocks has weight $2d$, an
increase already realized by a transversal CNOT on the control $X$ of
two Steane blocks.

Equation~\eqref{eq:escape} illustrates the same effect within a single
code family. Along the coordinate path with $r\ge2$, we have
$\dmin=(15/7)^r>4$, so every generator individually passes the
minimum weight test at $s=2$. Nevertheless, their product carries
$Z_j$ up in weight to $X_0$ and then out of the Pauli group.
Corollary~\ref{cor:time} pinpoints the word length up to which the
single call test can still be iterated. Thus, when both logical width
and word length are allowed to grow, divergent disjointness alone does
not exclude dense generation at each size, whereas at fixed logical
width Theorem~\ref{thm:width} restores the obstruction even for joint
gates across arbitrarily many identical blocks.

The preprint version of Ref.~\cite{Webster2022} (v2, Sec.~II and
Appendix B) instead restricts attention to families of logical
operators whose representative weight stays bounded by a constant
multiple $C_{\mathrm{w}}d$ across code sizes. Because any product of
$\tau$ calls maps an operator supported on $C_{\mathrm{w}}d$ wires to
one supported on at most $s^\tau C_{\mathrm{w}}d$ wires, this
assumption yields a size independent obstruction for fixed length
words. Extending that obstruction to words of arbitrary length
requires preventing a weight step by a factor $s$ from crossing the
cutoff, which is precisely the condition
$W_w(C_{\mathrm{w}}d)=W_w(sC_{\mathrm{w}}d)$
under which Sec.~\ref{sec:converse} builds an invariant algebra via
Eq.~\eqref{eq:algebra}.

\subsection{Partition distance and physical overhead}

Beyond spreading incoming errors, a faulty multiqubit gate can damage
all of its participating wires at once, a failure mode captured by the
partition distance of Sec.~\ref{sec:parts}.

Dua et al.~\cite{Dua2026} emphasize this distinction between code
distance and partition distance: in their $[[37,1,7]]$ and
$[[59,1,9]]$ codes studied under circuit noise, the single block phase
layers have partition distance three despite the differing code
distances. By contrast, for our coordinate path,
Eq.~\eqref{eq:coordinate} achieves partition distance $3^r$ in
\emph{all five} depth one layers, since a rotation couples two wires
of the same inner block only where that block is treated as a known
erasure.

This growing protection in every layer comes at the cost of a substantially
larger physical qubit overhead and unrestricted routing. Whereas
Dua et al.~\cite{Dua2026} also simulate noisy syndrome extraction on
their finite examples, our analysis treats recovery as ideal.
Comparing circuit level logical failure rates across these approaches
therefore awaits an explicit fault-tolerant recovery schedule for the
cyclic register.

\subsection{Remaining questions}

Our construction has encoding rate $15^{-(r+1)}$ and vanishing
relative distance, leaving three main open questions. First, can a
code family of growing distance and fixed logical width achieve dense
bounded spread generation when \emph{all} of its classwise packing
values remain bounded? Since $\dmax\le N/d$, a new argument will be
needed in the linear distance regime. Second, can a family with
geometrically local checks attain the logarithmic width in
Corollary~\ref{cor:geometry} using nonlocal bounded spread routing,
such as coherent qubit transport on a lattice in two or three
dimensions? The cyclic construction provides no such local embedding.
Third, which implementations of routing and noisy syndrome extraction
can achieve a full circuit level threshold when faults occur during
recovery as well as during the logical gates?

\begin{acknowledgments}
Q.Q. thanks Yuqing Rong and Guoyi Zhu for helpful discussions. We
thank the Physics Commons community for discussions and contributions
that helped shape the questions investigated here.
\end{acknowledgments}

\section*{Code and data availability}
All theorems are proved analytically within the article.
Appendix~\ref{app:trace} specifies the circuit and exact enumeration
for Figs.~\ref{fig:spread}(b)--\ref{fig:spread}(d). The minimum weight
data plotted in Figs.~\ref{fig:spread}(c) and \ref{fig:spread}(d),
together with the Python scripts that generate them and perform the
finite consistency checks, are openly available on
GitHub~\cite{BEPCode2026}.

\section*{Conflicts of interest}
The authors declare no conflict of interest.

\section*{AI use disclosure}
The authors used OpenAI Codex (GPT-6.3 Astra) to assist with
derivations, and Antigravity (Neon) to assist with writing and
polishing the text. The authors proposed the model and protocols,
checked the AI-assisted results, and take full responsibility for the
results and text.
\appendix
\section{Encodings and recovery along the path}\label{app:encoding}

\subsection{Binary seed codes}

For $h\in\{3,4\}$, let $n_h=2^h-1$ and label the physical coordinates
by the nonzero vectors $u\in\FF^h$. Writing $A_h$ for the
space of dimension $h$ of evaluations of all linear forms on these
coordinates and $J_h$ for the all ones vector, we define the seed
isometry
\begin{equation}
 F_h\ket{x}=2^{-h/2}\sum_{v\in A_h}\ket{v+xJ_h},
 \qquad x\in\FF .
 \label{eq:seed}
\end{equation}
Because every nonzero linear form evaluates to one on $2^{h-1}$
points, the two cosets are disjoint. The $X$ checks translate by $A_h$
and the $Z$ checks have binary labels in $(A_h+\langle J_h\rangle)^\perp$
(under the ordinary binary inner product), giving $n_h-1$ independent
commuting checks that uniquely specify the image of the isometry in
Eq.~\eqref{eq:seed}.

A pure logical $X$ operator has label in $J_h+A_h$ and therefore
minimum weight $2^{h-1}-1$. A pure logical $Z$ operator has label
orthogonal to $A_h$ with odd overlap with $J_h$, meaning that its
support contains an odd number of coordinates whose vector labels sum
to zero. While no single coordinate can satisfy this condition, any
two distinct nonzero vectors $u,v$ form a weight three triple
$\{u,v,u+v\}$ summing to zero, so the $Z$ distance is three. Since the
support of any normalizer Pauli is the union of its $X$ and $Z$
supports, allowing mixed type representatives cannot lower either
distance.

Under pairwise CNOT between two encoded blocks, each summation pair
$(v,w)$ transforms to $(v,v+w)$ and the logical coset bits map as
$(x,y)\mapsto(x,x+y)$, permuting the summation indices and realizing
an exact logical CNOT. At $h=4$, the two cosets have Hamming weights
in $\{0,8\}$ and $\{15,7\}$, respectively, so bitwise $T$ imparts
phases $1$ and $e^{-i\pi/4}$, implementing logical $T^\dagger$. At
$h=3$, every nonzero linear form has even weight and any two distinct
nonzero forms overlap on two coordinates, so
$A_3+\langle J_3\rangle\subseteq A_3^\perp$, with equality by
dimension. Applying the binary Fourier transform to
Eq.~\eqref{eq:seed} gives
\begin{equation}
 H^{\otimes 7}F_3\ket{x}
 =\frac{1}{4}\sum_{z\in A_3^\perp}(-1)^{x\,\wt(z)}\ket{z}
 =F_3H\ket{x},
\end{equation}
confirming that bitwise Hadamard acts as logical $H$ on the Steane
seed.

\subsection{Concatenation and the conversion map}

Starting from $B_0=I$, the recursion $B_{r+1}=B_r^{\otimes15}F_4$
preserves the transversal CNOT identity by induction, while applying
the seed $T$ gate identity level by level flips the sign of the
logical $T$ exponent once per concatenation level. Any pure normalizer
Pauli must commute with the checks of every child block and thus
induces a valid outer pattern: for logical $X$ (respectively $Z$) this
outer pattern activates at least seven (respectively three) children,
each contributing at least the child $X$ (respectively $Z$) distance.
Substituting minimum weight child representatives on a minimum outer
pattern attains the product, proving that $B_r$ has exact $X$ and $Z$
distances $7^r$ and $3^r$.

To build a deterministic unitary seed encoder $E_1$, we act on one
data wire and 14 ancillas initialized in $\ket{0}$, preparing four of
the ancillas in $\ket{+}$ via Hadamard gates. Ordering the wire labels
by increasing binary value, we form an invertible binary matrix whose
data column is $J_4$, whose four $\ket{+}$ columns are the coordinate
linear forms spanning $A_4$, and whose remaining columns are the first
standard basis vectors that increase the rank. Gaussian elimination
decomposes this matrix into CNOTs (replacing any wire swap by three
CNOTs), yielding a unitary Clifford circuit on the 15 qubit space that
implements Eq.~\eqref{eq:seed}.

Concatenating one seed encoder with 15 parallel encoders on disjoint
child blocks gives a recursive encoder $E_r$ whose internal gate count
and depth, in terms of $|E_1|$ and $\ell_1$, obey
\begin{equation}
 |E_r|=|E_1|\frac{15^r-1}{14},\qquad \ell_r=r \ell_1 .
 \label{eq:resources}
\end{equation}

For the outer conversion in Sec.~\ref{sec:construction}, let
$v_1,\ldots,v_4$ be an ordered basis of $A_4$ and let $u_1,u_2,u_3$ be
one of $A_3$. Padding $u_1,u_2,u_3$ and $J_3$ with zeros to length 15,
we specify the linear map
\begin{equation}
\begin{aligned}
 v_i&\longmapsto u_i\quad(1\le i\le3),\\
 v_4&\longmapsto e_8,\qquad J_4\longmapsto J_3 .
\end{aligned}
 \label{eq:convert}
\end{equation}
Because both lists are linearly independent, completing each
deterministically to an ordered basis as above defines an invertible
binary map sending $F_4\ket{x}$ to
$F_3\ket{x}\otimes\ket{+}\otimes\ket{0}^{\otimes7}$. Each elementary
row addition in its CNOT decomposition becomes one transversal CNOT
layer between two inner blocks, and reversing the sequence restores
the outer encoding after the seven rotations. To expose the coordinate
stage used in Sec.~\ref{sec:matching}, we simply factor the map into
the inverse of the first basis matrix followed by the second, keeping
the intermediate boundary as a slot.

\subsection{Reproducing the single cycle example}\label{app:trace}

For Fig.~\ref{fig:spread} we take $r=1$, order the four coordinate
forms by increasing bit significance, and place $J_4$ first in the
encoder and fifth among the specified columns of the source matrix in
Eq.~\eqref{eq:convert}, completing both conversion matrices in that
order. Each binary matrix is reduced to the identity from left to
right: whenever a diagonal pivot vanishes, we add the first lower row
containing a one in that column to the pivot row, and then add the
pivot row to every other row containing a one in that column in
increasing row order. Reversing these row additions gives the circuit,
with one layer per addition and one combined layer for the four
initial Hadamards, yielding $\ncv=159$, $\ell_1=130$, and $L=2146$.

At each boundary, only the slot carrying the logical operator
contributes to the minimum weight, and because inner stabilizers
preserve the outer Pauli pattern, the minimum is obtained by summing
the minimal inner block weights over each outer representative. During
conversion the inner block costs for $I,X,Z,Y$ are $0,7,3,7$, since
CNOT layers keep the two CSS sectors separate. During a rotation, we
propagate the active block's Pauli representatives through the partial
circuit to find its exact costs, while swapping $X$ and $Z$ costs on
all completed positions. Minimizing over the outer class is exact and
matches a direct enumeration of all $2^{14}$ seed representatives and
all $2^6$ Steane representatives.

\subsection{Erasing one or two specified positions}\label{app:erasures}

At a rotation boundary with known erasure set $\mathcal E=\mathcal E_j$
(Sec.~\ref{sec:erased}), let $V_{\mathcal E}$ denote the local
encoding on the positions in $\mathcal E$, including any partial
decoding and frame changes. For arbitrary physical errors $K_1,K_2$
acting on the discarded blocks, the operator
$V_{\mathcal E}^\dagger K_1^\dagger K_2 V_{\mathcal E}$ acts on at
most $|\mathcal E|\le2$ outer Steane coordinates. Because the Steane
code has distance three, its compression to the codespace is scalar,
satisfying the Knill--Laflamme condition for correcting arbitrary
errors on $\mathcal E$~\cite{KnillLaflamme1997}.

Tracing out the blocks in $\mathcal E$ (equivalent on ideal inputs to
tracing out the corresponding outer coordinates, since
$V_{\mathcal E}^\dagger V_{\mathcal E}=I$), decoding the retained
blocks, undoing completed rotations, and inserting a maximally mixed
state on $\mathcal E$ yields an outer channel that averages over all
Pauli errors supported on $\mathcal E$. We decode the outer Steane
code with a two erasure syndrome table specialized to $\mathcal E$:
for each syndrome arising from a Pauli on $\mathcal E$, we apply a
correcting Pauli supported on $\mathcal E$ with that syndrome. Any two
choices differ by a centralizing Pauli on $\mathcal E$, hence by a
stabilizer up to phase, so the recovery corrects their entire span
before re-encoding the slot. Outside the rotation sequence, recovery
simply decodes the intact blocks, inverts the outer prefix, and
re-encodes.

\subsection{Joint errors and the binary witness count}

To extend recovery to joint errors coupling discarded and surviving
blocks, we purify the recursive decoder by keeping all syndrome and
discard registers (leaving initialized ancillas implicit). For any
error $K$ in the linear span of correctable single qubit errors of a
seed block, a fixed syndrome decoder $\mathcal D_*$ acts as an
isometry satisfying
\begin{equation}
 \mathcal D_* K F_4\ket{\psi}=\ket{\psi}\otimes\ket{\eta_K},
 \label{eq:factor}
\end{equation}
for a possibly unnormalized environmental vector $\ket{\eta_K}$,
because the syndrome of each Pauli error identifies a correcting Pauli
up to a stabilizer and phase independently of $\ket{\psi}$.

For any fixed good support tree, we expand an arbitrary joint error in
tensor products across the 15 children. At a good parent node, every
good child decodes inductively to its clean data qubit tensored with
an environment state, while the at most one bad child leaves an
arbitrary map from its input qubit to a decoded qubit and an
environment. Expanding that map in an environment basis yields terms
acting on only one parent coordinate, so Eq.~\eqref{eq:factor} applies
term by term and restores the same factorization at the parent.

Applying this factorization to all good roots across all slots leaves
residual data errors acting solely on the known erased positions in
$\mathcal E_j$, possibly correlated with the retained environments.
Since the erasure recovery corrects the full operator span on
$\mathcal E_j$, every conditional channel on a good support is
corrected identically.

Finally, selecting two bad children recursively from each bad internal
node down to the leaves produces a full binary tree with $2^r-1$
internal nodes and $2^r$ distinct hit leaves (as distinct children
occupy disjoint blocks). Each fixed leaf set is hit with probability
at most $q^{2^r}$, and summing over all $\binom{15}{2}=105$ pair
choices per internal node gives Eq.~\eqref{eq:bad}. Across repeated
calls, the union bound uses only the single call support marginals.

\section{Gate layers and compilation}\label{app:compilation}

\subsection{Routing and connectivity}

Numbering the slots modulo $L$, the two involutions $j\mapsto -j$ and
$j\mapsto 1-j$ compose in that order to the cyclic shift
$j\mapsto j+1$. Because each involution decomposes into disjoint
two cycles of slot exchanges whose corresponding physical wire pairs
can be swapped in parallel, one shift call requires at most three
physical layers under unrestricted connectivity: one layer for the
$U_j$ and two swap layers. Since a wire permutation merely relabels
the output wires of each cone and a disjoint layer of one and
two wire gates has cone sizes at most two, their composition in
Eq.~\eqref{eq:shift} preserves $s,b\le2$.

To prove density explicitly, take unit determinant lifts of $T$ and
$HTH$, representing $\pi/4$ rotations about $Z$ and $X$. Their product
has trace
\begin{equation}
 2\cos^2(\pi/8)=1+1/\sqrt{2},
\end{equation}
whose field norm from $\mathbb Q(\sqrt{2})$ to $\mathbb Q$ is $1/2$.
Because the trace of any unitary of finite order is a sum of roots of
unity and hence an algebraic integer with integral norm, this product
has infinite order. Its powers are therefore dense in a circle
subgroup of $\mathrm{SU}(2)$, since every proper closed subgroup of a
circle is finite. Writing the two factors as
$\cos(\pi/8)I-i\sin(\pi/8)Z$ and $\cos(\pi/8)I-i\sin(\pi/8)X$ shows
that the product axis has nonzero $X$ and $Z$ components, so
conjugating it by the $Z$ rotation produces a second, nonparallel
axis. Their infinitesimal generators and Lie bracket span
$\mathfrak{su}(2)$, so the closed group contains all single qubit
rotations, which Eq.~\eqref{eq:isolate} and shift transport make
available on every slot.

Conjugating a CNOT by Hadamards on both endpoints reverses its
direction, and three directed CNOTs swap adjacent slots, allowing
arbitrary permutations of the logical qubits along the line. Conjugating a $Z$ rotation
on a target qubit by CNOTs from chosen control qubits generates a
rotation about the corresponding $Z$ string, and local basis changes
yield rotations about every nonidentity Pauli string. Their
infinitesimal generators span $\mathfrak{su}(2^L)$, proving projective
density on the full register. Multiple registers can be linked at the
same cone bound by adding pairwise CNOTs between their slot zeros.

\subsection{Five generators of depth one}

For each ordinary edge $(j,j+1)$, define $\Xi_j$ to act as
$U_j\otimes U_j^\dagger$ on slots $j$ and $j+1$ followed by exchanging
the two slots, so that on any logical inputs $\alpha,\beta$,
\begin{equation}
 \Xi_j\bigl(V_j\ket{\alpha}\otimes V_{j+1}\ket{\beta}\bigr)
 =V_j\ket{\beta}\otimes V_{j+1}\ket{\alpha}.
 \label{eq:edge}
\end{equation}
On the closing edge $(L-1,0)$, we define $\Xi_{L-1}$ analogously using
$U_{L-1}$. Since $U_{L-1}V_{L-1}=V_0H$ and $H^{-1}=H$, its logical
action is a swap accompanied by Hadamards on both endpoints.

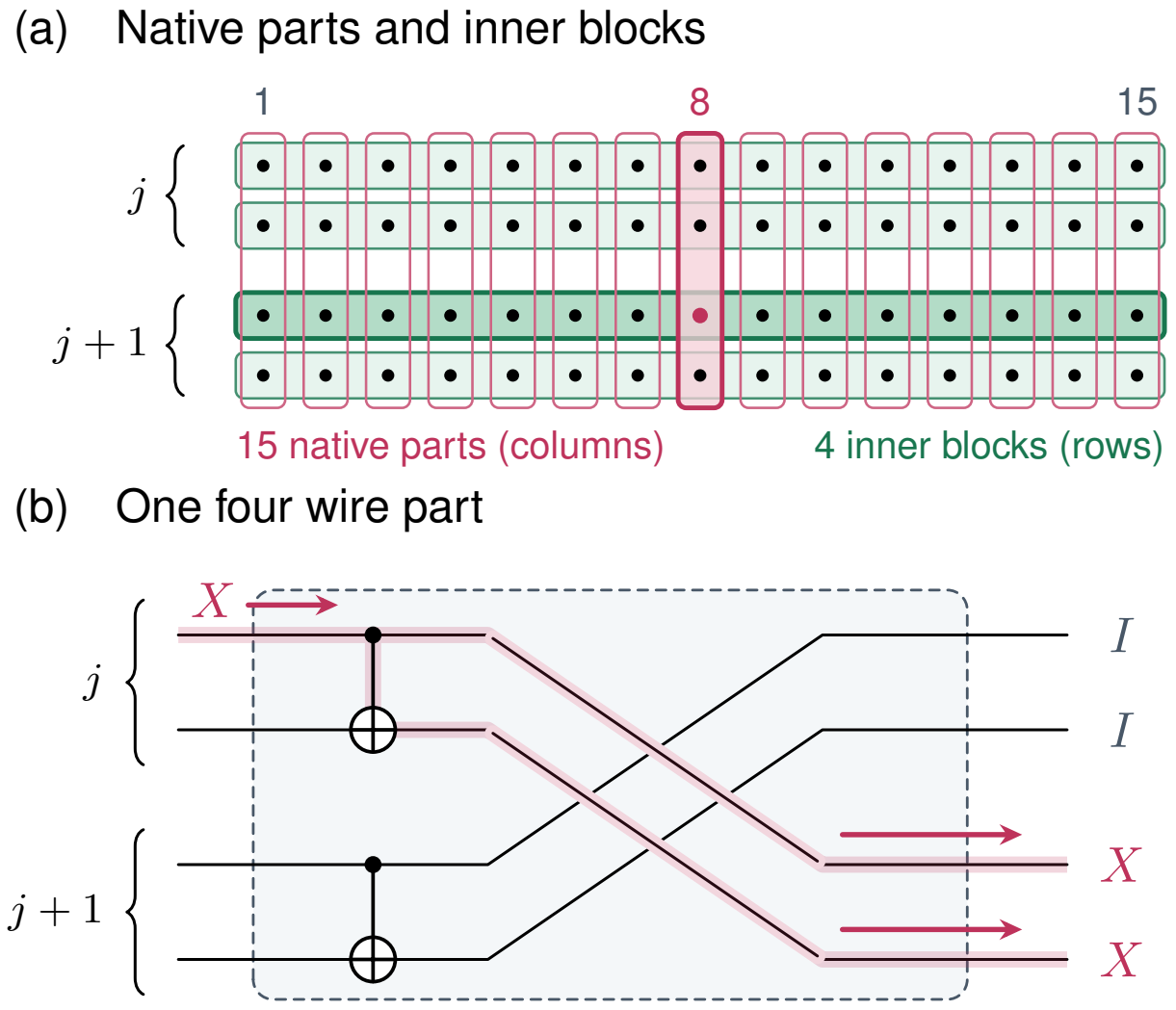
\begin{figure}[htbp]
\centering
\resizebox{.98\columnwidth}{!}{\begin{tikzpicture}[bep]
\path[use as bounding box] (0,7) rectangle (244,210);
\node[pnl] at (0,204) {(a)\quad Native parts and inner blocks};
\def\bepRows{177/1,165/2,147/3,135/4}
\begin{scope}
 \foreach \y/\b in \bepRows{
  \filldraw[fill=leaf!13,draw=cgreen!80,line width=.5pt,rounded corners=1.6pt]
   (44.5,\y-4.6) rectangle (230.5,\y+4.6);}
 \filldraw[fill=leaf!42,draw=cgreen,line width=.95pt,rounded corners=1.6pt]
   (44.5,147-4.6) rectangle (230.5,147+4.6);
 \foreach \i in {0,...,14}{
  \draw[crose!75,line width=.5pt,rounded corners=1.6pt]
   (50+12.5*\i-4.4,128.5) rectangle (50+12.5*\i+4.4,183.5);}
 \filldraw[fill=blush!30,draw=crose,line width=.95pt,rounded corners=1.6pt,fill opacity=.75]
   (50+12.5*7-4.4,128.5) rectangle (50+12.5*7+4.4,183.5);
 \foreach \i in {0,...,14}{\foreach \y/\b in \bepRows{
  \ifnum\i=7\ifnum\y=147\else\fill (50+12.5*\i,\y) circle (1.25pt);\fi
  \else\fill (50+12.5*\i,\y) circle (1.25pt);\fi}}
 \fill[crose] (50+12.5*7,147) circle (1.55pt);
 \foreach \i/\lab in {0/1,14/15}{
  \node[hint] at (50+12.5*\i,190) {\lab};}
 \node[hint,text=crose] at (50+12.5*7,190) {8};
 \draw[bracebar] (34,161)--(34,181);
 \draw[bracebar] (34,131)--(34,151);
 \node[anchor=east] at (27,171) {$j$};
 \node[anchor=east] at (27,141) {$j+1$};
 \node[hint,text=crose,anchor=west] at (44.5,120.5) {15 native parts (columns)};
 \node[hint,text=cgreen,anchor=east] at (230.5,120.5) {4 inner blocks (rows)};
\end{scope}
\node[pnl] at (0,108) {(b)\quad One four wire part};
\draw[lightdash,draw=slate,rounded corners=4pt,fill=frost!65] (48,10) rectangle (191,92);
\foreach \y/\v in {83/37,64/18,37/83,18/64}{
 \draw (33,\y)--(95,\y)--(162,\v)--(211,\v);}
\draw[overpass] (96,82.31)--(161,37.69);
\draw[overpass] (96,63.31)--(161,18.69);
\draw[draw=crose,line width=3.25pt,opacity=.2,line cap=butt] (33,83)--(95,83)--(162,37)--(211,37)
  (72,83)--(72,64)--(95,64)--(162,18)--(211,18);
\bepCX{72}{83}{64}
\bepCX{72}{37}{18}
\draw[bracebar] (26,57)--(26,90);
\draw[bracebar] (26,11)--(26,44);
\node[anchor=east] at (18,73.5) {$j$};
\node[anchor=east] at (18,27.5) {$j+1$};
\node[text=crose,font=\bepmath] at (40,90) {$X$};
\draw[crose,trace] (47,89)--(65,89);
\draw[crose,trace] (166,43)--(202,43);
\draw[crose,trace] (166,24)--(202,24);
\foreach \y in {83,64}\node[slate,font=\bepmath] at (222,\y) {$I$};
\foreach \y in {37,18}\node[crose,font=\bepmath] at (222,\y) {$X$};
\end{tikzpicture}}
\caption{\label{fig:part}\textbf{A four wire gate with a two output cone.}
(a) A conversion step of $\Xi_j$ acting on two retained blocks in each
of slots $j$ and $j+1$ ($r=1$, 60 wires). The same wires form 15 native
parts (pink columns) or four inner blocks (green rows), and every
column meets every row in exactly one wire. The red dot is the wire
shared by part 8 and the third block. A fault on a whole part therefore
hits each retained block at most once. (b) One native part: CNOTs
$\mathsf u$ and $\mathsf u^\dagger$ followed by exchange of the two
slots. An input $X$ on the first control reaches two outputs, whereas a
fault inside the gate (dashed box) can reach all four.}
\end{figure}

Grouping each one or two wire gate $\mathsf u$ in the disjoint layer
$U_j$ (including identities on idle wires) together with its copy
across the edge forms a single native unitary acting as
$\mathsf u\otimes \mathsf u^\dagger$ followed by wire exchange on at
most four wires. Because distinct groups are disjoint, $\Xi_j$ is a
depth one layer of at most four wire gates, each meeting every
retained inner block in at most one wire [Fig.~\ref{fig:part}(a)]. An
input fault on a single wire propagates only through its own
$\mathsf u$ or $\mathsf u^\dagger$ before relabeling, keeping the cone
sizes at most two, whereas an internal fault inside a native four wire
gate can affect all four outputs [Fig.~\ref{fig:part}(b)].

Let $\Xi_{\mathrm{e}}$ and $\Xi_{\mathrm{o}}$ denote the products of
$\Xi_j$ over ordinary edges with even and odd starting indices,
respectively. Together with $\Xi_{L-1}$ and the original $T_0$ and
$C_{01}$ gates, these form five generators of depth one with distinct
partitions. Logically, the product $\Xi_{\mathrm{e}}\Xi_{\mathrm{o}}$
is a single cycle of length $L$ for both parities of $L$: starting at
slot zero, it steps to one, traverses the odd indices in increasing
order, turns at the unmatched endpoint, and returns through the
remaining even indices in decreasing order.

Powers of this cycle transport $T_0$ to every logical wire and
$C_{01}$ to every adjacent pair along the cycle, while conjugating
$T_0$ by the closing exchange $\Xi_{L-1}$ yields $HTH$ on the last
wire alone, which the cycle likewise transports everywhere. Squaring
$T$ and $HTH$ produces $T^2$ and $HT^2H$ on any chosen wire, and their
product $T^2(HT^2H)T^2$ equals $H$ up to phase, giving exact access to
every single qubit Hadamard in $O(L)$ calls and density by the
preceding argument.

\subsection{Number of calls}

For the set of three generators, the inverse of $\bar S^j$ is
$\bar S^{2L-j}$ ($0<j<L$), so transporting a gate takes at most $2L$
shifts and any addressed $T$, $H$, or adjacent CNOT costs $O(L)$
calls. Bringing an arbitrary pair of slots together and restoring them
takes $O(L)$ adjacent swaps. The five generators of depth one obey the
same estimates along their cycle. Consequently, in either construction
any Clifford+$T$ circuit with $n_{\mathrm{g}}$ gates (over $H$, $T$,
and arbitrary CNOTs) compiles into $O(n_{\mathrm{g}}L^2)$ calls, on
top of the standard synthesis cost in $n_{\mathrm{g}}$ for
approximating a general target.

\section{Physical influence and logical Pauli spaces}\label{app:paulis}

\subsection{Testing the full single wire algebra}

We first show that for any fixed unitary $U$ and input wire $i$, there
exists a single qubit unitary whose conjugate under $U$ has
support equal to the entire forward cone $\cK_i$. For each
$y\in \cK_i$, isolate the terms carrying a nonidentity Pauli on $y$ in
the physical Pauli expansion of $U M_i U^\dagger$ as $M_i$ ranges over
single qubit operators. Since the image algebra acts nontrivially on $y$,
at least one such coefficient is a nonzero linear functional, and its
restriction to $\mathrm U(2)$ cannot vanish identically because the
Pauli unitaries span all $2\times2$ matrices. Its squared modulus is
therefore a real-analytic function that is not identically zero on the
connected group $\mathrm U(2)$, so the set where it is nonzero is open and
dense. Taking the finite intersection over all $y\in\cK_i$ yields a
single qubit unitary that reaches every output in $\cK_i$
simultaneously.

Applying this unitary error on wire $i$ with probability $p$ (and
identity otherwise) forces any uniform propagated local stochastic
rate $f(p)$ to satisfy
\begin{equation}
 p\le f(p)^{|\cK_i|},
 \label{eq:cone-necessity}
\end{equation}
which bounds $|\cK_i|$ as soon as $f(p)<1$ for some $p>0$. Similarly,
for an output $y$ with $b_y=|\{i:y\in\cK_i\}|$ predecessors, choosing
one predecessor uniformly at random and applying a singleton error
reaching $y$ gives a local stochastic input ensemble of rate $1/b_y$
that hits $y$ with probability one. Hence $f(p)\to0$ as $p\to0$ forces
$b_y$ to be uniformly bounded. Together with Eq.~\eqref{eq:noise}, these tests show that uniform
propagation in the physical support model is equivalent to bounded
forward and backward cones.

\subsection{Packing, subadditivity, and products}

Writing $\Rep(P)$ for the finite set of representatives of $P\ne0$
modulo global phase, we consider the classwise packing linear program
\begin{equation}
\begin{aligned}
 \text{maximize}\quad &\sum_{P'\in\Rep(P)} x_{P'},\\
 \text{subject to}\quad &x_{P'}\ge 0 \quad\text{for all } P'\in\Rep(P),\\
 &\sum_{P':\, i\in\supp(P')} x_{P'}\le 1 \quad\text{for all } i.
\end{aligned}
 \label{eq:lp}
\end{equation}
If $x$ is feasible with objective value $z>0$, normalizing $x/z$
yields a probability distribution on $\Rep(P)$ whose maximum wire
occupation is at most $1/z$. Conversely, $\mu/a(P)$ is feasible for
any optimal distribution $\mu$, so the optimum equals $\delta(P)$.
Because every representative occupies at least one wire, every
variable is bounded by one and the linear program attains a rational
optimal vertex, and clearing denominators yields a packing with repeated
representatives allowed.

Multiplying minimum weight representatives immediately gives
$w(P+Q)\le w(P)+w(Q)$. For occupation, sampling independently from
optimal distributions for $P$ and $Q$ and multiplying the draws
occupies a wire only if at least one factor occupies it, yielding
\begin{equation}
 a(P+Q)\le a(P)+a(Q).
\end{equation}
For a product of identical blocks, the stabilizer is the direct sum of
the single block stabilizers, so centralizer elements commute with
each block's generators separately and the representatives of a tuple
are precisely the Cartesian product of the component representative
sets. This confirms both product identities in Eq.~\eqref{eq:product}.

\subsection{Compression and the two Pauli bases}

If a physical Pauli $E'$ anticommutes with some stabilizer check $g$,
then $V^\dagger E' V=V^\dagger gE'gV=-V^\dagger E' V=0$, and otherwise
$E'$ lies in the centralizer and compresses to a logical Pauli up to
phase. For any representative $P'$ of $P$, the compressed expansion of
$UP'U^\dagger$ reproduces $\bar U P\bar U^\dagger$ up to phase, so
orthogonality of the Hermitian Pauli basis under normalized trace
guarantees the representative required for the forward inequality in
Eq.~\eqref{eq:transport}. For the backward step, fixing an ordering of
the physical Paulis once and selecting the first qualifying term for
each draw $Q'$ defines the induced distribution on representatives of
$P$.

For the eigenoperator argument in Sec.~\ref{sec:commutator}, let
$\langle Q,P\rangle$ denote the nondegenerate binary symplectic
pairing of logical Pauli labels across all blocks. Conjugation by $Q$
acts on $P$ with eigenvalue $(-1)^{\langle Q,P\rangle}$, so distinct
labels $P_1,P_2$ differ on at least one eigenvalue as $Q$ ranges over
a binary Pauli basis. If $OQO^\dagger Q^\dagger$ is scalar for every
basis element $Q$, then $O$ is a simultaneous eigenoperator and hence
proportional to a single Pauli. Applying this to the conjugates of a
binary basis of logical Paulis $P$ shows that the entire Pauli group
is preserved.
Any logical Clifford therefore induces a signed permutation of the
finite Hermitian Pauli basis. Since the Paulis span the full matrix
algebra, the kernel of this action consists solely of scalars, proving
that the projective Clifford group is finite.

\subsection{When only some parent classes pack well}

The monotonicity argument after Eq.~\eqref{eq:child} refines cleanly
when only a subset of parent classes has large disjointness. Suppose
$n_{\mathrm{f}}$ independent commuting stabilizer constraints are
imposed and $2n_{\mathrm{f}}+1$ independent parent labels each obey
$\delta\ge\delta_*$. Within their span, commutation with the
constraints imposes at most $n_{\mathrm{f}}$ linear equations, so a
row reduced basis of the kernel has dimension at least
$n_{\mathrm{f}}+1$, with each basis vector combining at most
$n_{\mathrm{f}}+1$ of the original labels (one free variable and at
most $n_{\mathrm{f}}$ pivots). At least one such basis vector lies
outside the constraint span of dimension $n_{\mathrm{f}}$ and thus
represents a nonidentity child class. By subadditivity its parent
occupation is at most $(n_{\mathrm{f}}+1)/\delta_*$, and inclusion of
parent representatives gives the same bound on its child occupation.
Consequently $\dmax(\mathrm{child})\ge \delta_*/(n_{\mathrm{f}}+1)$,
so any dense generating set of bounded spread on the child code obeys
$s^{4k'}\ge \delta_*/(n_{\mathrm{f}}+1)$.

\section{Local cleaning and uniform grid constants}\label{app:cleaning}

\subsection{Cleaning with nearby generators}

Let $\cS$ be the stabilizer subspace of the binary physical Pauli
space, with orthogonal complements taken relative to the symplectic
pairing throughout this appendix. For any region $A$, writing $\pi_A$
for restriction to $A$ and $\iota_A$ for extension by zero gives
$\langle x,\pi_A y\rangle=\langle\iota_A x,y\rangle$, and hence
\begin{equation}
 (\pi_A\cS)^\perp
 =\{x:\iota_A x\in\cS^\perp\}.
 \label{eq:restrict}
\end{equation}
When $A$ is cleanable, every vector $x$ on the right satisfies
$\iota_A x\in\cS$, so the restriction $\pi_A P$ of any
$P\in\cS^\perp$ pairs trivially with $(\pi_A\cS)^\perp$. Taking the
double orthogonal yields $\pi_A P\in\pi_A\cS$, meaning there exists a
stabilizer agreeing with $P$ on $A$. Expanding that stabilizer as a
sum of local generators and dropping every generator disjoint from $A$
preserves its restriction to $A$ while confining its support within
distance $R$ of $A$. Adding it to $P$ clears $A$ without altering the
logical class.

Now consider cleanable regions $A_j$ at pairwise distances greater
than $R$. Because every stabilizer generator of diameter at most $R$
intersects at most one region, any centralizing Pauli supported in
$\bigcup_j A_j$ restricts to a centralizing Pauli on each $A_j$
separately (after extension by zero). Since each $A_j$ is cleanable,
every individual piece is a stabilizer, and their sum is therefore a
stabilizer as well, confirming that the union is simultaneously
cleanable.

\subsection{Counting shell cells}

Let $\cQ$ be a coordinate box of side lengths at most $\lambda$ in
lattice cells. Along any periodic axis, the condition
$\lambda+2R<\Lambda/2$ lets us lift $\cQ$ and its radius $R$
neighborhood to an ordinary interval, whereas at open boundaries all
layers are clipped. Define the inner shell $A_{\mathrm{in}}$ as the
union of the first and last $2R$ cell layers of $\cQ$ along each axis,
and the exterior shell $A_{\mathrm{out}}$ as the radius $R$
neighborhood of $\cQ$ outside $\cQ$.
Counting these slabs (allowing overlaps) bounds the qubit counts in
both shells as
\begin{equation}
\begin{aligned}
 |A_{\mathrm{in}}|&\le 4D\rho R\,\lambda^{D-1},\\
 |A_{\mathrm{out}}|&\le 2D\rho R(\lambda+2R)^{D-1}.
\end{aligned}
 \label{eq:shells}
\end{equation}
If the shortest side of $\cQ$ is at most $4R$, then
$A_{\mathrm{in}}=\cQ$ and Eq.~\eqref{eq:box} gives $|\cQ|<d$, making
$\cQ$ trivially cleanable.

Otherwise, given any $P\in\cS^\perp$ supported in $\cQ$, cleaning
$A_{\mathrm{in}}$ using only nearby generators moves its support into
$(\cQ\setminus A_{\mathrm{in}})\cup A_{\mathrm{out}}$. Because these
two parts lie at distance greater than $R$, each piece belongs to
$\cS^\perp$ separately, and the exterior piece has weight strictly below
$d$ by Eq.~\eqref{eq:shells} and is thus in $\cS$. Removing it leaves
an equivalent representative inside a box shrunk by $4R$ along every
axis, and induction on the largest side reduces to the base case
above, establishing Eq.~\eqref{eq:box}.

\subsection{System size and the choice of offset count}

We first verify the distance bound $d\le C_1\Lambda^{D-1}$ for a
constant $C_1$ independent of the system size. On an
open cube, $d>6D\rho R(\Lambda+2R)^{D-1}$ would make the entire cube
cleanable, contradicting $k\ge1$. With periodic axes, assume first
that $\Lambda\ge32R$. Split each axis into eight intervals of lengths
$\lfloor\Lambda/8\rfloor$ or $\lceil\Lambda/8\rceil$, and mark the
first $R$ layers of every interval as walls. The complementary boxes
have side at most $\lceil\Lambda/8\rceil$ and satisfy the periodic
lifting condition. Hence if Eq.~\eqref{eq:box} holds at
$\lambda=\lceil\Lambda/8\rceil$, all boxes are simultaneously
cleanable and every logical operator fits on the at most
$8D\rho R\Lambda^{D-1}$ wall qubits. In either case $d$ is bounded by
a constant multiple of $\Lambda^{D-1}$, and for $\Lambda<32R$ the
trivial volume bound $d\le\rho\Lambda^D$ is absorbed by enlarging
$C_1$.

Setting $\alpha=1/(D-1)$, we choose $\gamma>0$ satisfying
\begin{equation}
 4R\gamma<1/2,\qquad
 6D\rho R(4R\gamma)^{D-1}<1 ,
\end{equation}
and set $\nw=\lfloor\gamma\min\{\Lambda,d^\alpha\}\rfloor$. Whenever
$\gamma\min\{\Lambda,d^\alpha\}\ge2$, we have $\nw\ge2$ and hence
\begin{equation}
\begin{gathered}
 2\nw R+2R\le 4\nw R<\Lambda/2,\\[2pt]
 6D\rho R(2\nw R+2R)^{D-1}<d,
\end{gathered}
\end{equation}
together with $\nw\ge(\gamma/2)\min\{1,C_1^{-\alpha}\}d^\alpha$. The
remaining range has bounded $d$, where the trivial bound $M_D(P)\ge1$
yields Eq.~\eqref{eq:gridpack} after adjusting $C$.

\subsection{Remainders and periodic joins}

Along each axis, dividing the $\Lambda$ cells into full intervals of
length $\nw R$ (possible since $4\nw R<\Lambda/2$) and merging any
shorter trailing remainder into the preceding interval yields
intervals of lengths between $\nw R$ and $2\nw R$. Between consecutive intervals
$\mathcal I_i$ and $\mathcal I_{i+1}$ (including across a periodic
join), walls starting at the shared offset $jR$ are separated by
$|\mathcal I_i|$, leaving an unmarked gap of length
$|\mathcal I_i|-R<2\nw R$. At an open boundary, the initial and final
unmarked segments have lengths $jR$ and
$|\mathcal I_{\mathrm{last}}|-(j+1)R$, both at most $2\nw R$. Every
complementary box is a Cartesian product of these gaps, and any two
distinct boxes are separated along at least one coordinate by $R$
intervening wall layers (distance at least $R+1$), verifying both
hypotheses used to clean the complement in Sec.~\ref{sec:geometry}.

\clearpage
\onecolumngrid
\section{Summary of results}\label{app:summary}

Table~\ref{tab:results} collects the main theorems and corollaries of
the paper together with the assumptions on the code, the generating
unitaries, and the noise model under which each holds.

\begin{table}[ht!]
\caption{\label{tab:results}Summary of results. Every call is a
unitary that preserves one fixed product codespace. Here $s$ bounds
the forward spread of every call, $d$ is the code distance, $k$ the
number of logical qubits per block, $\dmin$ the minimum fractional
disjointness of the nonidentity logical Paulis of one block, $\Delta$
the disjointness with distinct representatives, and $\tau_\epsilon$
the worst case number of calls for an addressed $\pi/4$ rotation about
$X$ or $Z$ at diamond error $\epsilon<1/(2\sqrt{2})$.}
\begin{ruledtabular}
\begin{tabular}{p{0.13\textwidth}p{0.34\textwidth}p{0.48\textwidth}}
Result & Setting & Conclusion\\ \hline
Theorem~\ref{thm:cyclic}\newline Sec.~\ref{sec:construction}
& Explicit cyclic register at concatenation level $r$. Three
 generators, or five generators of depth one, with $s,b\le2$. Local
 stochastic input noise at rate $p$, with ideal recovery between calls
& $k=L=\Theta(r)$, $N=15^{r+1}L$, $3^r\le d\le3^{r+1}$. Dense
 logical group, and partition distance at least $3^r$ in every layer
 for the depth one set. Output rate at most $\sqrt{2p}$ before
 recovery, and logical error per call vanishes as $r\to\infty$ for
 $p<1/210$. Approximating an addressed $H_0$ to diamond error below
 $1/2$ needs at least \mbox{$(r+1)\log_2(7/3)$} calls, and $O(r)$
 calls suffice\\[2pt]
Theorem~\ref{thm:width}\newline Sec.~\ref{sec:converse}
& Any stabilizer code and $m\ge1$ identical blocks, with calls of
 forward spread at most $s$ generating a dense group
& $\dmin\le s^{2k+1}$ and $\dmax\le s^{4k}$, uniformly in $m$.\newline
 $\max\{w_{\max}/d,\dmax/\dmin\}\le\sum_{j=0}^{2k-1}s^j$\\[2pt]
Corollary~\ref{cor:time}\newline Sec.~\ref{sec:short}
& Any stabilizer code and $m\ge1$ identical blocks, with calls of
 forward spread at most $s>1$ (density not assumed)
& Every word of $\tau$ calls with $s^{\tau+1}<\dmin$ maps each
 logical Pauli of weight $d$ to a Pauli, so
 $\tau_\epsilon\ge\log_s\dmin-1$\\[2pt]
Theorem~\ref{thm:packing}\newline (parent)\newline Secs.~\ref{sec:kernels}, \ref{sec:axes}
& Cyclic register of Theorem~\ref{thm:cyclic} at concatenation level $r$
& $(15/7)^r\le\Delta\le\dmin\le(15/7)^{r+1}$, and for the cyclic
 generators both $k$ and $\tau_\epsilon$ are $\Theta(\log\dmin)$\\[2pt]
Theorem~\ref{thm:packing}\newline (frozen)\newline Sec.~\ref{sec:freezing}
& Any number of copies of the cyclic register after imposing
 consistent commuting logical Pauli constraints, with $k'\ge1$ free
 logical qubits in the resulting child code and dense generators of
 forward spread at most $s>1$
& Packing lower bound is inherited: $\dmin(\mathrm{child})\ge(15/7)^r$.
 Remaining width obeys \mbox{$k'\ge[r\log_s(15/7)-1]/2$} (uniformly in
 the number of identical copies of the child code)\\[2pt]
Theorem~\ref{thm:geometric}\newline Sec.~\ref{sec:geometry}
& Stabilizer generators of diameter at most $R$ on a lattice in $D\ge2$
 dimensions, with at most $\rho$ qubits per cell, open or periodic
 boundaries, any $k\ge1$, and no assumption on excitation mobility
& $\min_{P\ne0}M_D(P)/D\ge Cd^{1/(D-1)}$, so both $\Delta$ and
 $\dmin$ obey this lower bound, with $C>0$ depending only on $D,\rho,R$\\[2pt]
Corollary~\ref{cor:geometry}\newline Sec.~\ref{sec:geometry}
& Codes of Theorem~\ref{thm:geometric} and any number of identical
 blocks, with calls of fixed forward spread $s>1$ that may couple
 distant wires
& $\tau_\epsilon\ge\log_s d/(D-1)-O(1)$. If the group is dense, also
 $k\ge\log_s d/[2(D-1)]-O(1)$\\
\end{tabular}
\end{ruledtabular}
\end{table}
\twocolumngrid

\bibliography{references}
\end{document}